\documentclass[10pt,a4paper,twocolumn]{article}
\usepackage{graphicx,amsfonts,amsmath,amssymb,bm}
\usepackage{authblk,xcolor,multirow}
\usepackage[normalem]{ulem}
\usepackage[linktocpage=true,colorlinks=true,linkcolor=blue,citecolor=green,urlcolor=blue,pdfborder={0 0 0}]{hyperref}
\usepackage{booktabs}
\usepackage{placeins}
\usepackage{tabularx}
\usepackage{makecell}
\usepackage{array}
\newcolumntype{L}{>{\raggedright\arraybackslash}X}
\usepackage{multirow}
\definecolor{augustine}{rgb}{0.90,0.45,0.00}%

\newif\ifshowrevisions
\showrevisionstrue

\definecolor{todored}{rgb}{0.8,0.1,0.1}

\newcommand{\Nq}{N_q}

\newcommand{\Mz}{M_{z=2}}
\newcommand{\UF}{U_F}
\newcommand{\Wtr}{W}
\newcommand{\Minf}{M_\infty}
\newcommand{\ket}[1]{\left\lvert #1 \right\rangle}
\newcommand{\swname}[1]{\texttt{#1}}

\begin{document}

\title{\bfseries Prethermal Floquet dynamics of Ising magnets with drift-corrected tensor networks}

\author[1]{Augustine Kshetrimayum}
\author[1]{Roman Rausch}
\author[1,2,*]{Saeed S.~Jahromi}
\author[3]{Sukhbinder Singh}
\author[1,2,4]{Rom\'{a}n Or\'{u}s}

\affil[1]{Multiverse Computing, San Sebasti\'{a}n, Spain}
\affil[2]{Donostia International Physics Center, San Sebasti\'an, Spain}
\affil[3]{Multiverse Computing, Toronto, Canada}
\affil[4]{Ikerbasque Foundation for Science, Bilbao, Spain}

\date{\today}

\makeatletter
\let\PaperTitle\@title
\let\PaperAuthors\@author
\twocolumn[
\begin{@twocolumnfalse}
\maketitle
\begin{quote}
\begin{abstract}
Recent experiments on error-mitigated quantum processors revealed
long-lived magnetization oscillations in a periodically driven Ising
magnet on heavy-hex lattices of up to 74 qubits, in a regime reported
to lie beyond the reach of leading classical methods.
Here we use graph-based projected entangled-pair states (gPEPS) and
matrix-product states evolved with the time-dependent variational
principle (TDVP) to simulate these prethermal dynamics over timescales 
exceeding those achieved on quantum hardware and identify the origin of magnetic oscillations.
For gPEPS, we extrapolate in the accumulated truncation error and
introduce a drift correction that exploits the weak dependence of
the oscillatory component on bond dimension to separate it from the
slow drift induced by truncation. Our approach requires neither explicit 
belief propagation nor a full contraction of the tensor network. 
For TDVP, we introduce an extrapolation of the magnetization to vanishing 
accumulated projection residual.
Both methods reproduce the measured oscillations and track them for
40 Floquet cycles, ten cycles beyond the longest quantum experiment
and more than three times the depth of the previous classical benchmark.
Site-resolved Fourier spectra of the magnetization reveal a pronounced
peak corresponding to a period of 4.8 Floquet cycles on boundary
spins, with no comparable peak on interior spins of the same
coordination. The oscillation persists on an
infinitely long ladder, where a finite fraction of spins remain on
the boundary. In the two-dimensional bulk, our simulations reveal a prethermal 
plateau but resolve no oscillation at this period, indicating that the observed 
oscillations originate predominantly from the boundary.
Our results overturn the reported quantum advantage for this
magnetization benchmark with modest classical resources.
\end{abstract}
\end{quote}
\vspace{1.5em}
\end{@twocolumnfalse}
]
\makeatother
\begingroup
\renewcommand{\thefootnote}{*}
\footnotetext{Corresponding author: \href{mailto:saeed.jahromi@dipc.org}{saeed.jahromi@dipc.org}}
\endgroup

\section{Introduction}
\label{sec:intro}

Periodically driven Ising magnets generally heat until their initial
spin polarization is lost. When heating is slow, however, the
magnetization can oscillate about a nonzero value for many drive
cycles, revealing a long-lived prethermal
regime~\cite{Kuwahara2016,Abanin2017,Else2017}.
Characterizing this regime requires large systems and long evolution
times, precisely the conditions under which entanglement growth makes
classical simulation difficult. The same regime maps naturally onto a
digital quantum processor, because the stroboscopic evolution is a
repeated layer of gates. This has turned the simulation of driven Ising
magnets into a recurring testbed for quantum advantage experiments,
particularly on the heavy-hex lattice of superconducting qubits. In
2023, a simulation of kicked Ising dynamics on a 127-qubit processor was
reported as evidence of quantum utility beyond the reach of classical
methods~\cite{IBMkickedisingNat2023}. Subsequent tensor-network and
Pauli-propagation calculations reproduced the experimental results, in
several cases with greater
accuracy~\cite{TindallBPPRX2024,PatragPEPS2024,ZalatelMPOIBM2023,XiangPEPOIBM2023,Begusic2024}.
These studies showed that benchmarking quantum hardware against
classical methods that fall short of the state of the art can lead
to premature claims of quantum
advantage~\cite{KshetrimayumQadvantagereview,rausch2026qctrl}.

Leviatan \emph{et al.} recently studied a periodically driven
mixed-field Ising magnet on heavy-hex patches of 51 and 74 qubits on an
IBM Heron processor~\cite{QedmaFloquet2026}. At these parameters, the
drive admits neither a high-frequency expansion nor a small-step Trotter
interpretation, and the state becomes strongly entangled while the
magnetization remains measurable. Using the QESEM error-mitigation
framework~\cite{QESEM2025}, the authors tracked the magnetization for
30 cycles at 51 qubits and 27 cycles at 74 qubits, with a
cross-check of selected cycles on Quantinuum H2 and Helios trapped-ion processors. The
magnetization oscillated with a period of four to five drive cycles, and
its amplitude decreased only slowly with system size. From this, the
authors inferred that the oscillation survives in the thermodynamic
limit of heavy-hex ladders, where a finite fraction of the spins remains
on the boundary. Whether it also survives in the infinite
two-dimensional lattice, where all spins belong to the bulk, remained
open. The classical benchmarks in the same study addressed only the
early dynamics. Sparse Pauli-path simulations, projected entangled-pair
operators and matrix-product states lost convergence within about
seven cycles, a heuristic fidelity-corrected TEBD
scheme~\cite{HeuristicTEBD2026} did not carry over to 74 qubits, and
projected entangled-pair states with belief
propagation~\cite{TindallBPPRX2024} reached about 12 cycles at bond
dimension $D=700$. The authors concluded that the late-cycle dynamics
lay beyond the reach of the classical methods they tested.

Here we show that classical simulation of this system extends
beyond the reach of the quantum hardware. Using two independent
tensor-network methods, we reproduce the measured oscillations at 51 and
74 qubits and track them for 40 Floquet cycles, ten and thirteen
cycles beyond the respective experiments. At 51 qubits, both methods
accurately reproduce the experimental results for 15 cycles even
without correcting for finite bond dimension. Extrapolation extends
the range of reliable simulations to 21 cycles, while drift correction
further extends it to 40 cycles, more than three times the depth of
the previous classical benchmark.
We calibrate all procedures against exact dynamics on
a 35-qubit patch and apply them to the larger systems without
further adjustment. For both system sizes, the root-mean-square
deviations of the drift-corrected gPEPS results from the experimental
measurements are comparable to the reported experimental uncertainties.

Our first approach uses graph-based projected entangled-pair
states (gPEPS) that follow the connectivity of the heavy-hex
lattice~\cite{Verstraete2004,JahromiOrus2019,PatragPEPS2024}.
A mean-field treatment of the tensor environment, without explicit
belief propagation, combined with an efficient GPU implementation,
allows us to reach bond dimensions as large as $D=1100$ on finite
patches and $D=1275$ on the infinite two-dimensional lattice, to our
knowledge the largest reported for PEPS simulations of heavy-hex
dynamics. At comparable bond dimensions, our results agree more closely
with the reference magnetization data than the previously reported
PEPS-BP simulations~\cite{QedmaFloquet2026}. We introduce two tools
to extend the simulations beyond the regime of direct convergence with
bond dimension. The first extrapolates the magnetization to zero
accumulated truncation error. The second is a drift correction that
exploits the weak dependence of the oscillatory component of the
magnetization on bond dimension to separate it from the slow drift
induced by truncation. The complete set of gPEPS simulations
requires only modest computational resources
(Section~\ref{sec:results_cost}).

Independently, we evolve matrix-product states using the
time-dependent variational principle
(TDVP)~\cite{Haegeman2011,Haegeman2016,Paeckel2019} with bond
dimensions reaching $\chi=4096$, and introduce an extrapolation of
the magnetization to vanishing accumulated squared projection residual,
a measure of how much of the exact time evolution lies outside the
variational space accessible to the matrix-product state.

Beyond extending the reach of classical simulations, our results
provide a physical explanation for the long-lived magnetization
oscillations observed in the experiment. A Fourier analysis of the
site-resolved magnetization reveals that these oscillations originate
predominantly from boundary spins with two neighbors, which oscillate
with a period of approximately 4.8 Floquet cycles. Interior spins with
the same coordination and junctions with three neighbors exhibit no
discernible oscillation at this period. Among spins with two neighbors,
the fraction residing on the boundary decreases only from 0.83 at
35 qubits to 0.71 at 74 qubits, explaining why the oscillations remain
pronounced even on the largest experimental patch. The distinction
between boundary and bulk dynamics becomes particularly clear when
comparing the two thermodynamic limits. On an infinitely long heavy-hex
ladder of fixed width, where a finite fraction of the spins remains on
the boundary, our TDVP simulations resolve the same oscillation observed
on the finite lattices. In the infinite two-dimensional heavy-hex
lattice, where the boundary fraction vanishes, our gPEPS simulations
reveal a persistent prethermal plateau but no detectable oscillation at
this period. These findings suggest that the prethermal plateau is an
intrinsic property of the bulk, whereas the long-lived oscillations
observed in the experiment are predominantly a boundary phenomenon.

\begin{figure}[!t]
\centering
\includegraphics[width=\columnwidth]{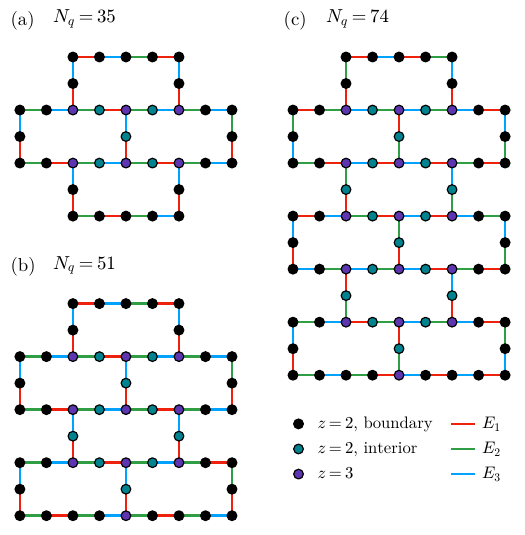}
\caption{\label{fig:geometries}
\textbf{Heavy-hex lattices.} (a)--(c) The lattices with $\Nq=35$, 51,
and 74 qubits. Black and teal circles mark boundary and interior spins
with $z=2$, respectively, and purple circles mark junctions with $z=3$.
Red, green, and blue bonds identify the gate sets $E_1$, $E_2$, and
$E_3$ of each lattice.
Appendix~\ref{app:finite_geometries} gives the site counts of each
lattice and the site ordering of the matrix-product state.}
\end{figure}

\begin{figure*}[!t]
\centering
\includegraphics[width=0.9\textwidth]
{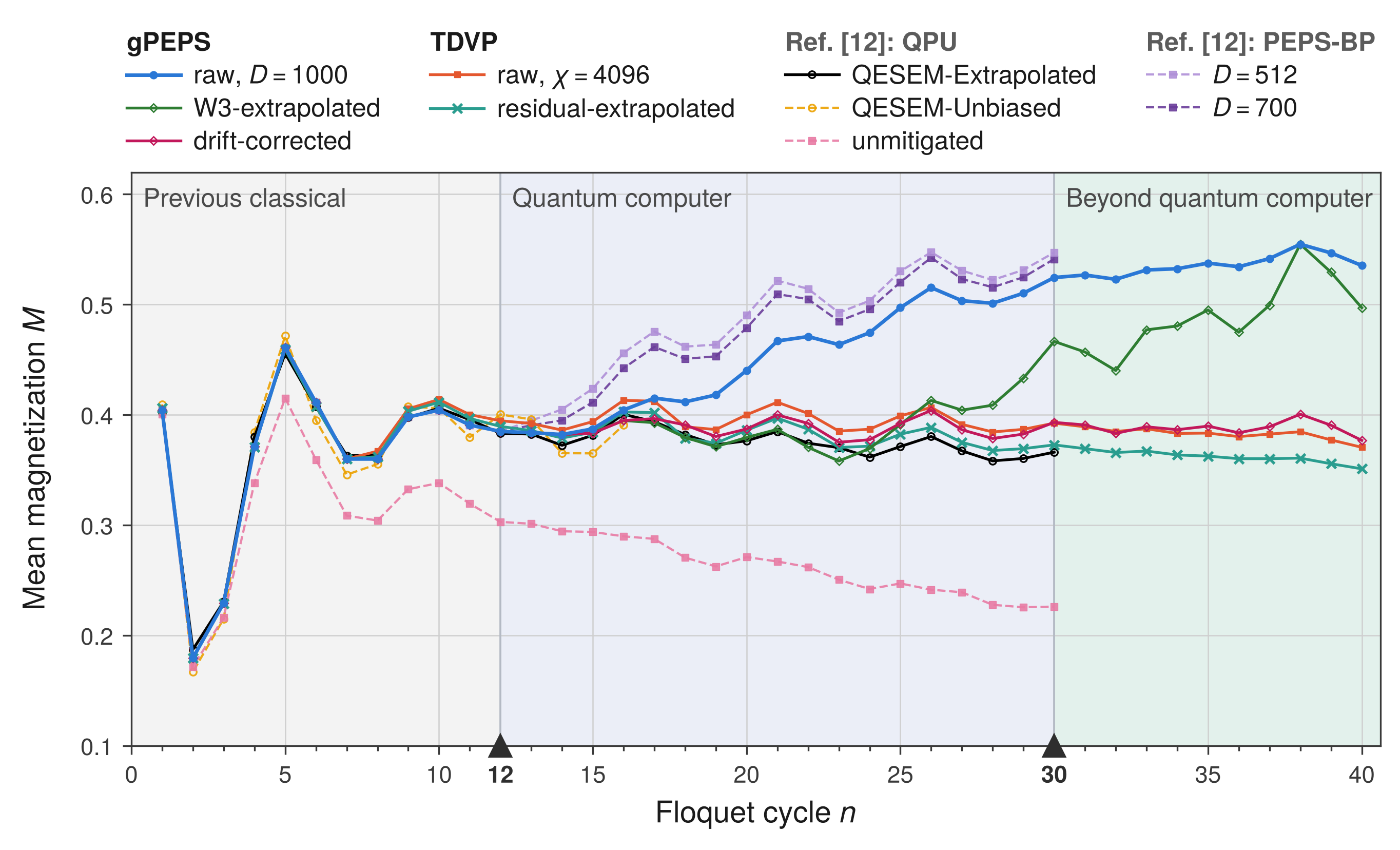}
\caption{\label{fig:dc51}
\textbf{Magnetization dynamics at 51 qubits.}
Mean magnetization $M$ on the 51-qubit lattice of
Fig.~\ref{fig:geometries}(b) over 40 Floquet cycles. Raw gPEPS at $D=1000$ (blue)
drifts upward after cycle 15. Green shows the gPEPS extrapolation
before drift correction and orange squares show TDVP at $\chi=4096$.
Drift-corrected gPEPS (magenta) and residual-extrapolated TDVP (teal)
reproduce the measured oscillations (black) through cycle 30 and track
them through cycle 40. Shaded regions and triangles mark the limits
of the previous classical simulation (cycle 12) and of the experiment
(cycle 30). The experimental data and PEPS-BP
results are from Leviatan \emph{et al.}~\cite{QedmaFloquet2026}.}
\end{figure*}

\section[Model, observables and geometries]{Model, observables and geometries}
\label{sec:model}

We study a periodically driven mixed-field Ising magnet on the heavy-hex
lattice, using the drive implemented by Leviatan \emph{et al.}~\cite{QedmaFloquet2026}.
The $\Nq$ spins are initially polarized along the positive $z$ axis,
corresponding to the qubit product state
$\ket{\psi_0}=\ket{0}^{\otimes \Nq}$. Each drive cycle combines
rotations of individual spins about the transverse $x$ and longitudinal
$z$ axes with Ising interactions between neighboring spins. The bonds
are divided into three sets $E_1,E_2,E_3$, shown in different colors
in Fig.~\ref{fig:geometries}. Bonds of the same color share no
sites, so all Ising gates within a given set can be applied in parallel.

One Floquet cycle consists of three successive steps, one for each bond
set. In step $k$, every spin first rotates about $x$ by $\theta_x$ and
then about $z$ by $\theta_z$. A two-spin $ZZ$ rotation of angle
$\theta_{zz}$ follows on every bond in $E_k$. The evolution over one
period is therefore
\begin{gather}
\UF = U_3 U_2 U_1, \notag\\
U_k = e^{-i\theta_{zz} C_k/2}\,
       e^{-i\theta_z Z_\Sigma/2}\,
       e^{-i\theta_x X_\Sigma/2},
\label{eq:UF}
\end{gather}
where $X_\Sigma=\sum_i X_i$, $Z_\Sigma=\sum_i Z_i$, and
$C_k=\sum_{\langle i,j\rangle\in E_k}Z_iZ_j$, with $X_i$ and $Z_i$ the
Pauli operators on site $i$. After $n$ complete cycles, the state is
$\ket{\psi_n}=\UF^n\ket{\psi_0}$. Both tensor-network methods simulate
the same Floquet evolution. In gPEPS, we apply the individual gates
directly to the tensor network, whereas in TDVP we express each layer
$U_k$ as a unitary evolution generated by an equivalent time-independent
Hamiltonian, as described in Appendix~\ref{sec:methods_tdvp}.

We use the drive parameters
\begin{equation}
(3\theta_x,\,3\theta_z,\,\theta_{zz})=(1.57,\,0.34,\,1.05)
\label{eq:params}
\end{equation}
in radians. The factors of three account for the three successive
rotations about each of the $x$ and $z$ axes within one Floquet cycle,
while each bond undergoes a single $ZZ$ rotation. These parameters
were chosen to combine rapid entanglement growth with a long-lived,
experimentally measurable magnetization~\cite{QedmaFloquet2026}.
The interaction angle $\theta_{zz}$ is of order unity, placing the
drive outside the small-step Trotter regime.

To follow the loss of the initial polarization, we measure the
longitudinal magnetization after each complete cycle. We consider both
the average over the full lattice and the average over the set
$V_{z=2}$ of sites with two nearest neighbors,
\begin{align}
M(n) &= \frac{1}{\Nq}\sum_{i=1}^{\Nq}\langle Z_i\rangle_n,
\label{eq:M}\\
\Mz(n) &= \frac{1}{|V_{z=2}|}\sum_{i\in V_{z=2}}\langle Z_i\rangle_n,
\label{eq:Mz2}
\end{align}
where $\langle Z_i\rangle_n=\langle\psi_n\rvert Z_i\lvert\psi_n\rangle$.
The magnetization oscillations observed experimentally are most
clearly resolved in $\Mz$, making it the natural observable for a
direct comparison with the finite-size analysis of Leviatan
\emph{et al.}~\cite{QedmaFloquet2026}.

The finite heavy-hex lattices form ladders up to two hexagonal
plaquettes wide. We consider the 51- and 74-qubit patches studied
experimentally, containing six and nine plaquettes, respectively,
together with a 35-qubit patch containing four plaquettes, for which
exact time evolution provides a benchmark. As shown in
Fig.~\ref{fig:geometries}, we distinguish three classes of
sites: boundary and interior sites with two neighbors ($z=2$), and
junctions with three neighbors ($z=3$). Comparing boundary and
interior spins at fixed coordination allows us to disentangle the
influence of lattice coordination from that of proximity to the
boundary on the oscillatory response. To investigate the two
thermodynamic limits, we further consider an infinitely long
heavy-hex ladder with a 23-site unit cell
(Fig.~\ref{fig:infinite_geometries}(a)) and the infinite
two-dimensional heavy-hex lattice with five- and ten-site unit cells
(Fig.~\ref{fig:infinite_geometries}(b)).

\begin{figure*}[!t]
\centering
\includegraphics[width=0.86\textwidth]
{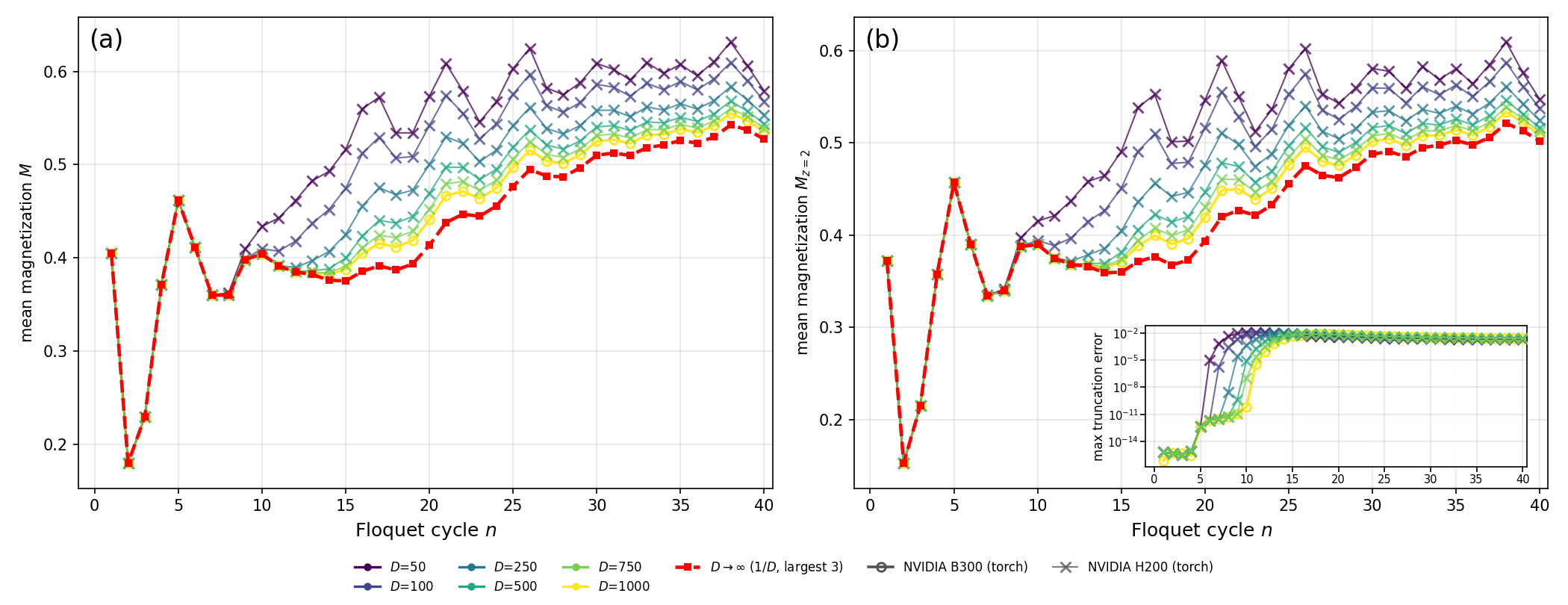}\\[1ex]
\includegraphics[width=0.86\textwidth]{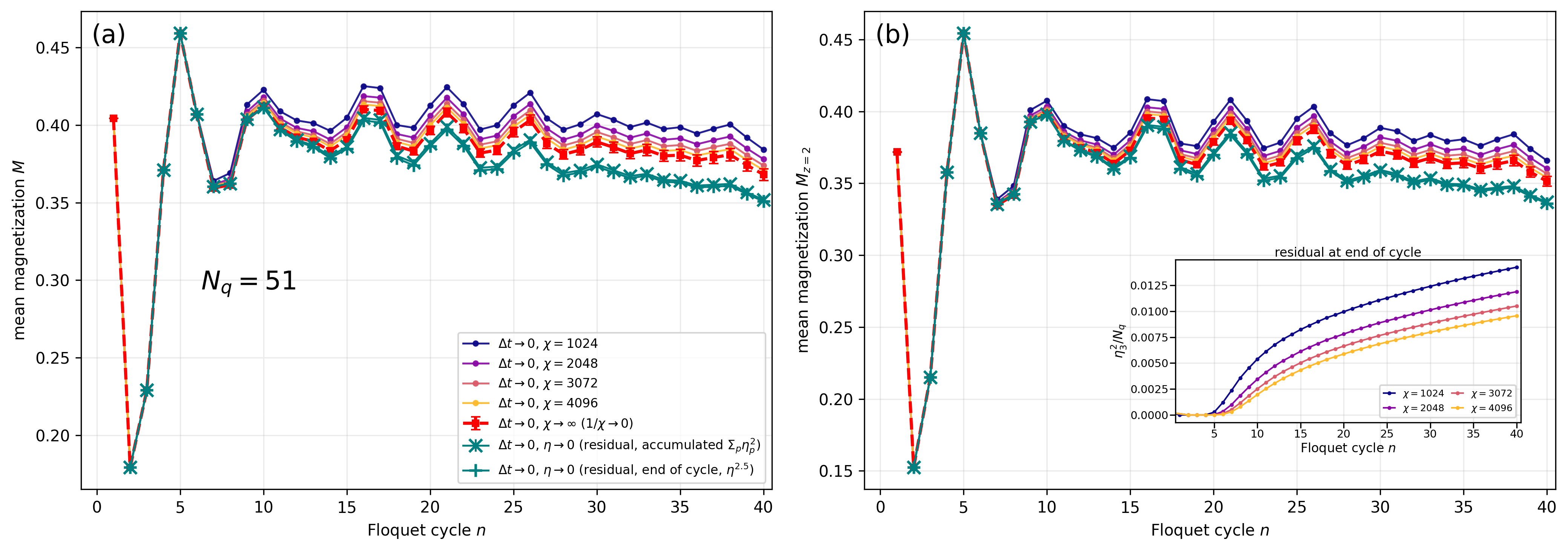}
\caption{\label{fig:conv51}\label{fig:conv51tdvp}
\textbf{Bond-dimension dependence of the magnetization on the
51-qubit heavy-hex lattice.} The left panels show the mean
magnetization $M$ and the right panels show the magnetization $\Mz$
of spins with two neighbors. The top row shows gPEPS results for
bond dimensions ranging from $D=50$ (purple) to $D=1000$ (yellow).
The red dashed curves show extrapolations in $1/D$ using the three
largest bond dimensions. The inset shows the maximum truncation
error per cycle. The bottom row shows TDVP results for $\chi=1024$
to $4096$, each extrapolated to $\Delta t\to0$. Red dashed curves
show the extrapolation in $1/\chi$. Teal crosses and plus signs
show extrapolations using the accumulated projection residual and
the residual at the end of each cycle, respectively. The inset
shows the end-of-cycle projection residual. For both methods, extrapolation in the
inverse bond dimension leaves a systematic drift at late cycles.}
\end{figure*}

\section{Results}
\label{sec:results}

Figure~\ref{fig:dc51} illustrates the central result of this work. On
the 51-qubit lattice, drift-corrected gPEPS and residual-extrapolated
TDVP remain in close agreement over 40 Floquet cycles and reproduce
the error-mitigated measurements of Leviatan \emph{et al.}~\cite{QedmaFloquet2026}
throughout the 30-cycle experimental window. By comparison, the
previous classical benchmark reached only 12 cycles. We achieve this
improvement in three successive stages, each extending the range of
reliable simulations. Uncorrected simulations reach cycle 15
(Section~\ref{sec:results_plain}), error extrapolation extends this
range to cycle 21, and drift correction further extends it to cycle 40
(Section~\ref{sec:results_horizons}).

\subsection{Raw magnetization dynamics at finite bond dimension}
\label{sec:results_plain}

Throughout this work, we refer to tensor-network results obtained
before any extrapolation or correction for finite-bond-dimension
effects as \emph{raw} results. For TDVP, the raw results already
include the extrapolation to vanishing integration time step,
$\Delta t\to0$.

We first examine the raw tensor-network results to assess how long
the two methods can reliably track the magnetization as entanglement
grows under the drive. On the 51-qubit patch, gPEPS and TDVP agree
with each other and with the experimental measurements through
15 Floquet cycles. This agreement holds for both the mean
magnetization $M$ and the magnetization $\Mz$ of spins with two
neighbors (Figs.~\ref{fig:dc51} and~\ref{fig:dc51_mz2}, and
Fig.~\ref{fig:raw_horizon}). Even without correcting for
finite-bond-dimension effects, both methods thus extend the range
of reliable classical simulations by approximately three cycles
beyond the PEPS-BP benchmark reported by Leviatan
\emph{et al.}~\cite{QedmaFloquet2026}. A quantitative comparison
with PEPS-BP at matched bond dimensions is presented below.

In gPEPS, each spin is represented by a tensor, and each bond of
the heavy-hex lattice carries a virtual index of dimension $D$.
We apply the two-spin gates using the simple-update
algorithm~\cite{Jiang2008,JahromiOrus2019}, which approximates the
environment of the updated tensor pair through the weights on its
neighboring bonds. For the dynamics considered here, we find that
the approximate Vidal gauge maintained by the simple update is
sufficient, eliminating the need for additional, intermittent
regauging through belief propagation~\cite{TindallBP2023}. This
allows us to reach bond dimensions as large as $D=1000$ on a
single GPU for the 51-qubit system. Figure~\ref{fig:conv51} shows
the evolution of both magnetizations as $D$ increases from 50 to
1000. Although truncation sets in around cycle 5 at $D=50$ and
cycle 9 for $D\geq500$ (Fig.~\ref{fig:conv51}(b), inset), its
effect on the magnetization becomes appreciable only at later
cycles (Fig.~\ref{fig:dev51}). This illustrates that local
observables can remain accurately resolved even after the available
bond dimension begins to constrain the evolution of the many-body
state.

For the independent TDVP simulations, we map each heavy-hex patch
onto a one-dimensional chain following the site ordering shown in
Fig.~\ref{fig:mps_mapping}. We evolve the resulting
matrix-product state under the three layer Hamiltonians defined
in Appendix~\ref{sec:methods_tdvp}. We employ two-site TDVP while
the bond dimension grows and switch to one-site TDVP once it
reaches the prescribed maximum $\chi$. For each bond dimension
between $\chi=1024$ and $4096$, we perform simulations at five
different integration time steps ranging from $\Delta t=1$ to
$0.05$ and extrapolate the magnetization to $\Delta t\to0$
(Fig.~\ref{fig:conv51}).

To assess convergence, we compare simulations spanning at least a
factor of two in bond dimension within each method, examine the
systematic dependence of the magnetization on bond dimension, and
independently compare the gPEPS and TDVP results
(Appendix~\ref{sec:methods_convergence}). These complementary checks
are particularly important because a slowly varying systematic bias
can remain undetected when comparing only neighboring bond
dimensions. Together, they establish cycle 15 as the limit of
consistent agreement between the two methods for both observables.

To assess the accuracy of the simple-update approximation, we
compare our raw gPEPS results with the published PEPS-BP
simulations~\cite{QedmaFloquet2026} at matched bond dimensions on
the 51-qubit lattice. Over Floquet cycles 11--17, the
root-mean-square deviation of $M$ from the residual-extrapolated
TDVP reference is $1.5\times10^{-2}$ for gPEPS and
$3.7\times10^{-2}$ for PEPS-BP at $D=512$. At $D=700$, the
corresponding deviations are $0.9\times10^{-2}$ and
$2.7\times10^{-2}$, respectively. A similar two- to threefold
reduction in deviation is obtained using the error-mitigated
experimental measurements as the reference (Table~\ref{tab:bp}).
These results demonstrate that, for the Floquet dynamics considered
here, the approximate environment provided by the simple update
is sufficient to achieve higher accuracy than the published
PEPS-BP simulations without the additional computational overhead
of explicit belief propagation.

\begin{figure*}[!t]
\centering
\includegraphics[width=0.72\textwidth]{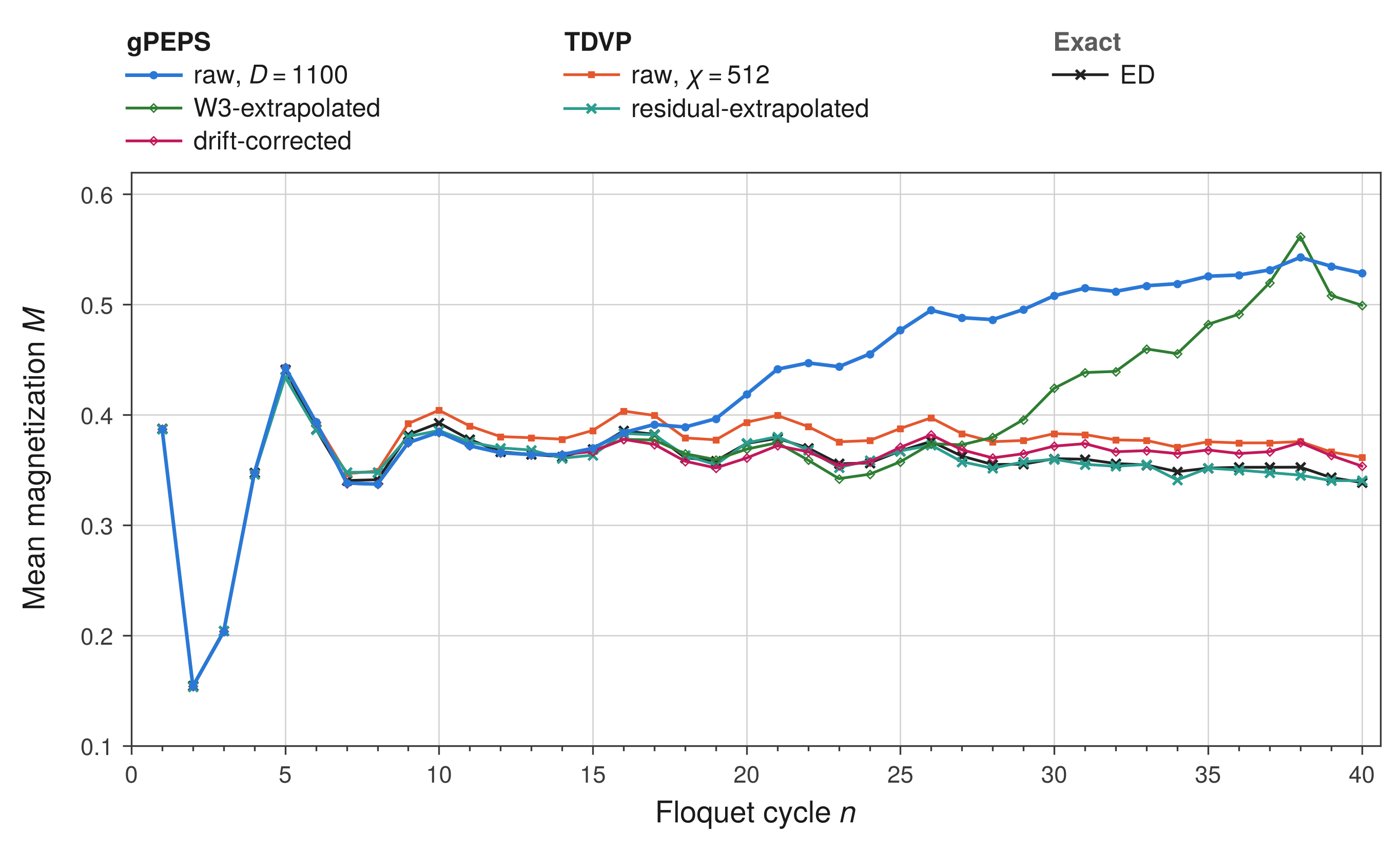}
\caption{\label{fig:dc35}
\textbf{Validation of gPEPS and TDVP against exact dynamics at
35 qubits.} The curves show the mean magnetization $M$ on the
35-qubit lattice of Fig.~\ref{fig:geometries}(a) over
40 Floquet cycles for exact statevector evolution (black), raw gPEPS at $D=1100$
(blue), drift-corrected gPEPS (magenta), raw TDVP at $\chi=512$
(orange), and residual-extrapolated TDVP (teal). The green curve
shows the extrapolated gPEPS magnetization before drift correction.
Both corrected estimates reproduce the oscillations in the exact
dynamics through cycle 40.}
\end{figure*}

Beyond cycle 15, the two methods exhibit qualitatively different
finite-bond-dimension effects. In the raw gPEPS simulations, the
magnetization develops a pronounced upward drift, while the
oscillatory component remains clearly visible. The raw TDVP
magnetization remains closer to the prethermal plateau, although
comparison with exact dynamics on the 35-qubit patch reveals a
smaller systematic upward bias (Fig.~\ref{fig:dc35}). Increasing
the bond dimension reduces these deviations only slowly, and
conventional extrapolations in $1/D$ or $1/\chi$ fail to eliminate
the systematic bias (Fig.~\ref{fig:conv51}). As entanglement grows,
the bond dimension alone therefore provides an increasingly poor
measure of the accuracy of the simulated magnetization. This
motivates an extrapolation based directly on the errors incurred
during time evolution, quantified by the discarded weight in gPEPS
and the projection residual in TDVP.

\subsection{Error extrapolation and drift correction}
\label{sec:results_horizons}

\begin{table}[!t]
\centering
\footnotesize
\setlength{\tabcolsep}{4pt}
\begin{tabular}{llrrrr}
\toprule
 & & \multicolumn{4}{c}{rms deviation, cycles} \\
\cmidrule(lr){3-6}
 & & 22--25 & 26--30 & 31--35 & 36--40 \\
\midrule
35q & $M$, raw            & 94.1 & 132.9 & 163.8 & 185.2 \\
35q & $M$, corrected        &  2.4 &   8.0 &  14.2 &  17.3 \\
35q & $\Mz$, raw          & 88.6 & 125.8 & 155.3 & 176.2 \\
35q & $\Mz$, corrected      &  2.2 &   8.6 &  14.6 &  18.8 \\
51q & $M$, raw            & 91.5 & 127.0 & 153.7 & 170.0 \\
51q & $M$, corrected        &  2.0 &   5.1 &  11.5 &  16.2 \\
51q & $\Mz$, raw$^\dagger$     & 101.2 & 136.0 &   -- &   -- \\
51q & $\Mz$, corrected$^\dagger$ &   5.5 &   3.9 &   -- &   -- \\
74q & $\Mz$, raw$^\dagger$     & 111.6 & 136.0 &   -- &   -- \\
74q & $\Mz$, corrected$^\dagger$ &   4.2 &   3.9 &   -- &   -- \\
\bottomrule
\end{tabular}
\caption{\textbf{Accuracy of the gPEPS magnetization before and
after drift correction.} Each column gives the root-mean-square
deviation from the reference in units of $10^{-3}$ over the indicated
Floquet cycles. Raw results use the largest bond dimension for each
lattice. The references are exact dynamics at 35 qubits, TDVP for
$M$ at 51 qubits, and error-mitigated measurements~\cite{QedmaFloquet2026}
for $\Mz$ ($\dagger$) through cycle 30 at 51 qubits and cycle 27 at
74 qubits. Dashes indicate windows without experimental data.}
\label{tab:rms}
\end{table}

To extend the simulations beyond the regime of direct convergence
with bond dimension, we introduce three tools that exploit the
numerical errors accumulated
during the time evolution of each tensor network. For gPEPS, we use
the accumulated weight discarded during bond truncation, first to
extrapolate the magnetization and then, at later cycles, to correct
its drift. For TDVP, we use
the projection residual associated with the restriction of the
dynamics to the matrix-product-state manifold. We first
calibrate all three procedures against exact dynamics on
the 35-qubit patch, for which the full statevector evolution is
accessible over all 40 Floquet cycles (Fig.~\ref{fig:dc35}). We
subsequently apply the same procedures to the 51- and 74-qubit
patches without retuning. The experimental measurements are used
exclusively to assess the accuracy of the resulting predictions.

For gPEPS, we sum the relative discarded weights over all updated
bonds and all Floquet cycles through $n$ to obtain the accumulated
truncation error $\Wtr_D(n)$ at each bond dimension $D$. This
quantity measures the truncation incurred during the simple update,
while the error associated with the mean-field approximation to the
tensor environment is not explicitly accounted for. We assess the
accuracy of this approximation through comparisons with exact
dynamics and independent TDVP simulations. At each cycle, we fit
the magnetization as a function of $\Wtr_D(n)$ using a
three-parameter ansatz containing linear and $\Wtr_D^{3/2}$ terms,
with the exponent determined from the 35-qubit calibration
(Appendix~\ref{app:w3}). We refer to this extrapolation as W3.
Extrapolating to vanishing accumulated
discarded weight extends the range of reliable magnetization
estimates on the 51-qubit patch from cycle 15 to cycle 21, where
it agrees with the references to within $10^{-2}$. The background
windows used below end earlier because they are selected by the
sweep-spread criterion of Appendix~\ref{app:drift}.

At later cycles, the accumulated truncation error becomes substantial
even at the largest accessible bond dimensions, limiting the accuracy
of the extrapolation to zero discarded weight. Interestingly, while
the mean magnetization becomes increasingly sensitive to the bond
dimension, its oscillatory component remains remarkably robust. On
the 51-qubit patch, the oscillatory components extracted independently
at $D=500$, $700$, and $1000$ agree to within
$(1\text{--}2)\times10^{-3}$, even where the raw magnetizations
differ by as much as $0.1$. We exploit this separation of timescales
to correct the slow truncation-induced drift while preserving the
physical oscillations. We first estimate the prethermal background
from the extrapolated magnetization over an early time window in
which the extrapolation remains stable. For the 51-qubit system,
this window spans cycles 11--17 for $M$ and 11--19 for $\Mz$.
At later cycles, we fit the magnetization obtained at the largest
bond dimension to a quadratic function of the accumulated discarded
weight. Subtracting this smooth trend isolates the oscillatory
component, which we then combine with the estimated prethermal
background to reconstruct the drift-corrected magnetization
(Appendix~\ref{app:drift}).

In one-site TDVP, the projection residual $\eta$ quantifies the
component of the Hamiltonian evolution that lies outside the tangent
space of the matrix-product-state manifold. Its time integral
provides an upper bound on the growth of the state error
(Appendix~\ref{app:tdvp_residual}), motivating its use as an
extrapolation variable. We evaluate the residual at the end of each
Floquet cycle and accumulate its squared norm per site up to cycle
$n$. At each cycle, we fit the magnetization obtained at different
bond dimensions $\chi$ as a linear function of this accumulated
quantity and extrapolate to vanishing residual. We adopt this linear
dependence as the simplest empirical ansatz supported by the
comparison with exact dynamics at 35 qubits. As an independent
consistency check, we also perform an extrapolation using only the
residual at the end of cycle $n$, raised to an exponent $\alpha=2.5$
calibrated on the same system. At 51 qubits, both procedures yield
nearly identical magnetization dynamics through cycle 40 and
substantially reduce the systematic bias of the conventional
$1/\chi$ extrapolation (Fig.~\ref{fig:conv51}).

\begin{figure*}[!t]
\centering
\includegraphics[width=0.72\textwidth]
{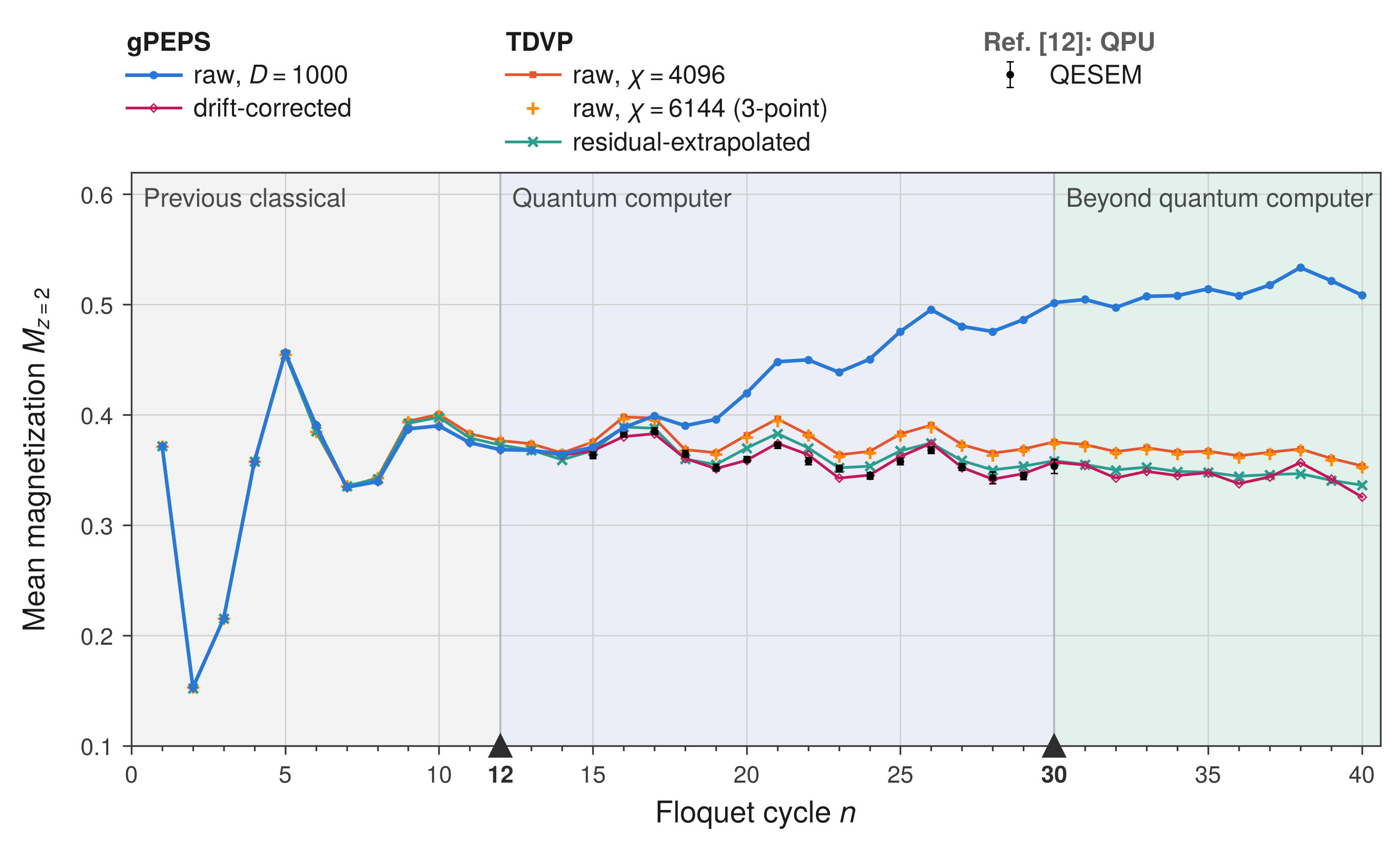}\\[1ex]
\includegraphics[width=0.72\textwidth]
{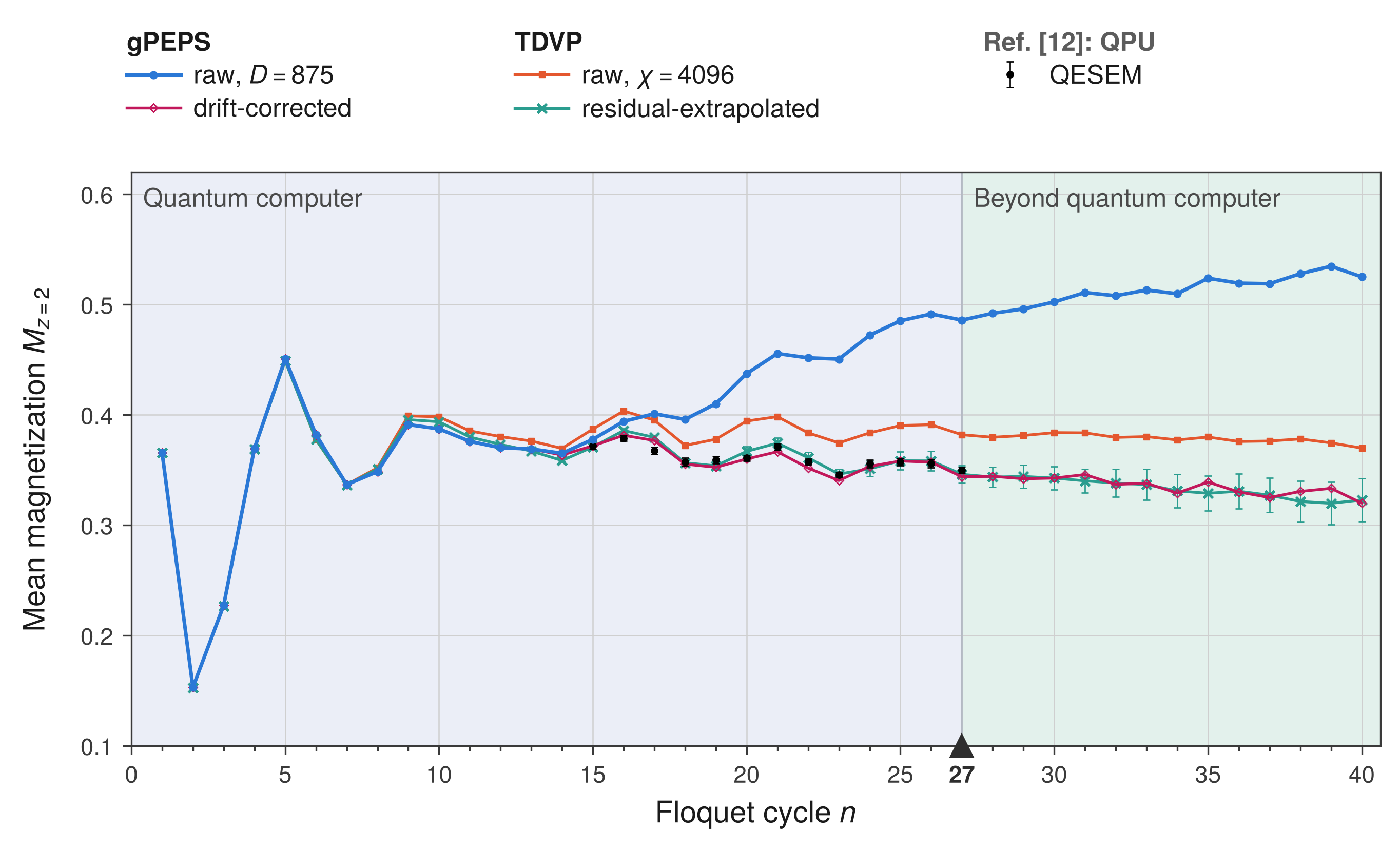}\\
\caption{\label{fig:dc51_mz2}\label{fig:dc74_mz2}
\textbf{Magnetization dynamics on the 51- and 74-qubit heavy-hex lattices.}
Magnetization $\Mz$ of spins with two neighbors over 40 Floquet cycles
for $\Nq=51$ (top) and $\Nq=74$ (bottom), the lattices of
Fig.~\ref{fig:geometries}(b,c). The panels compare raw gPEPS
at $D=1000$ and $D=875$, respectively (blue), drift-corrected gPEPS
(magenta), raw TDVP at $\chi=4096$ (orange), residual-extrapolated
TDVP (teal), and the error-mitigated experimental measurements of
Leviatan \emph{et al.}~\cite{QedmaFloquet2026} (black, with $1\sigma$
error bars). Orange plus signs in the upper panel show an additional
TDVP calculation at $\chi=6144$. The shaded regions indicate the
evolution beyond the last experimentally accessible Floquet cycle,
corresponding to cycle 30 at 51 qubits and cycle 27 at 74 qubits.
At 51 qubits (cycles 15--30), each corrected
method lies within $1\sigma$ of the hardware measurement at 12 of
16 cycles. All 16 gPEPS estimates and 15 of the 16 TDVP estimates
lie within $3\sigma$. At 74 qubits (cycles 15--27), each method lies
within $1\sigma$ at 6 of 13 cycles. All 13 gPEPS estimates and at
least 11 of the 13 TDVP estimates lie within $3\sigma$.}
\end{figure*}

\paragraph{Calibration against exact dynamics.}
Figure~\ref{fig:dc35} illustrates the accuracy of both procedures on
the 35-qubit patch. For gPEPS at $D=1100$,
drift correction reduces the root-mean-square deviation of the mean
magnetization from the exact result by more than an order of
magnitude over cycles 36--40, from $1.85\times10^{-1}$ to
$1.73\times10^{-2}$ (Table~\ref{tab:rms}). The remaining systematic
deviation arises primarily from the slow decay of the exact
prethermal plateau, approximately $10^{-3}$ per cycle, which is not
captured by the constant background estimated from the early-time
dynamics. The oscillatory component, however, remains well resolved.
For TDVP, we deliberately restrict the bond
dimension to $\chi\leq512$ to reproduce the regime of limited
entanglement capacity encountered on the larger patches. While the
raw TDVP magnetization develops a systematic upward bias at late
cycles, the residual-extrapolated results closely follow the exact
dynamics throughout all 40 Floquet cycles.

\subsection{Prethermal oscillations beyond the experiment}
\label{sec:results_7174}

Having calibrated both methods against exact dynamics at 35 qubits,
we apply them to the experimentally studied 51- and 74-qubit heavy-hex
lattices without further adjustment. Figure~\ref{fig:dc51} shows
the resulting mean magnetization $M$ at 51 qubits, and
Fig.~\ref{fig:dc51_mz2} compares
the magnetization $\Mz$ of spins with two neighbors on both
lattices obtained from
our tensor-network simulations with the error-mitigated experimental
measurements of Leviatan \emph{et al.}~\cite{QedmaFloquet2026}.
On both lattices, the magnetization oscillates about a slowly
decaying prethermal plateau with a period of approximately 4.8
Floquet cycles. At 51 qubits, both drift-corrected gPEPS and
residual-extrapolated
TDVP reproduce the observed oscillations throughout the experimentally
accessible time window, which extends to cycle 30. At 74
qubits, where the window extends to cycle 27, both methods reproduce
the oscillation with larger scatter relative to the experimental
error bars (caption of Fig.~\ref{fig:dc51_mz2}). For the
drift-corrected gPEPS simulations, the
root-mean-square deviations from the experimental measurements over
cycles 22--30 and 22--27 are approximately $5\times10^{-3}$ and
$4\times10^{-3}$, respectively (Table~\ref{tab:rms}), comparable to
the corresponding mean experimental uncertainties of $4\times10^{-3}$
and $3\times10^{-3}$.

Beyond the experimental window, both methods continue to resolve the
magnetization oscillations through cycle 40, extending the accessible
dynamics by ten Floquet cycles at 51 qubits and thirteen at 74 qubits.
At 40 cycles, the simulations reach more than three times the depth
of the previous classical benchmark, which lost convergence after
about 12 cycles~\cite{QedmaFloquet2026}.
Despite the different tensor-network representations and extrapolation
procedures employed, both approaches consistently resolve an oscillation
period of approximately 4.8 Floquet cycles. At 51 qubits, the main discrepancy between
the two methods at late times is a small systematic offset in the
mean magnetization, consistent with the uncertainty in estimating
the slow decay of the prethermal plateau discussed in
Section~\ref{sec:results_horizons}. Since spins with two neighbors
occur both on the boundary and in the interior of the heavy-hex
lattice, the persistence of the oscillations in $\Mz$ motivates a
closer examination of their spatial origin.

\begin{figure*}[!t]
\centering
\includegraphics[width=\textwidth]{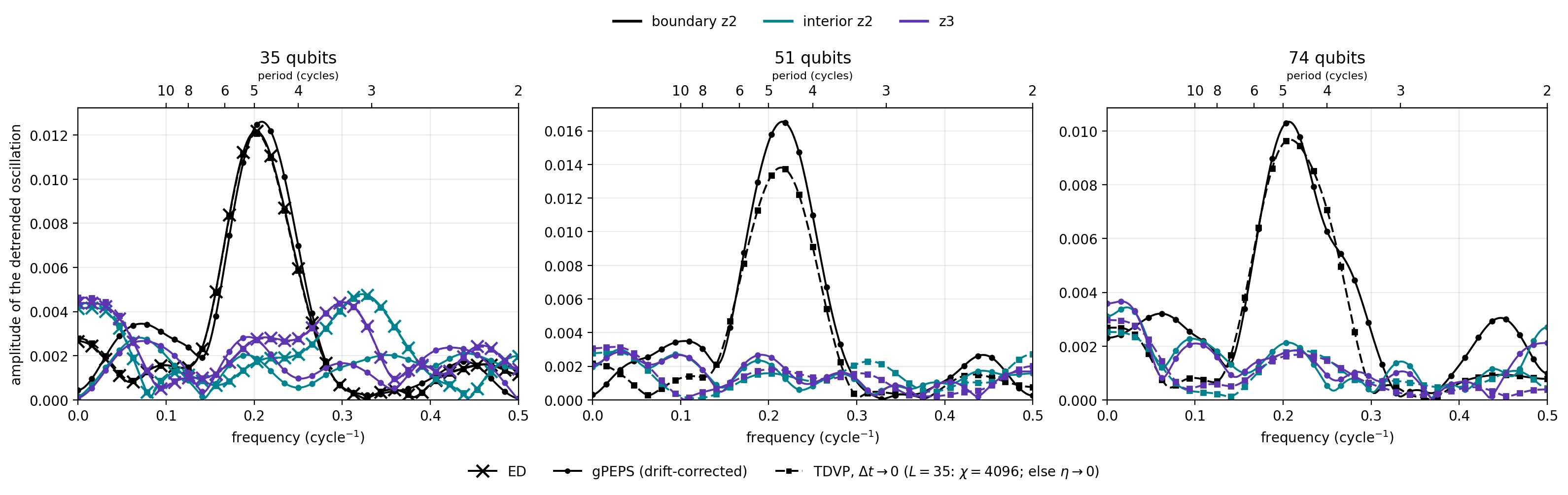}\\[1.2ex]
\includegraphics[width=0.49\textwidth]{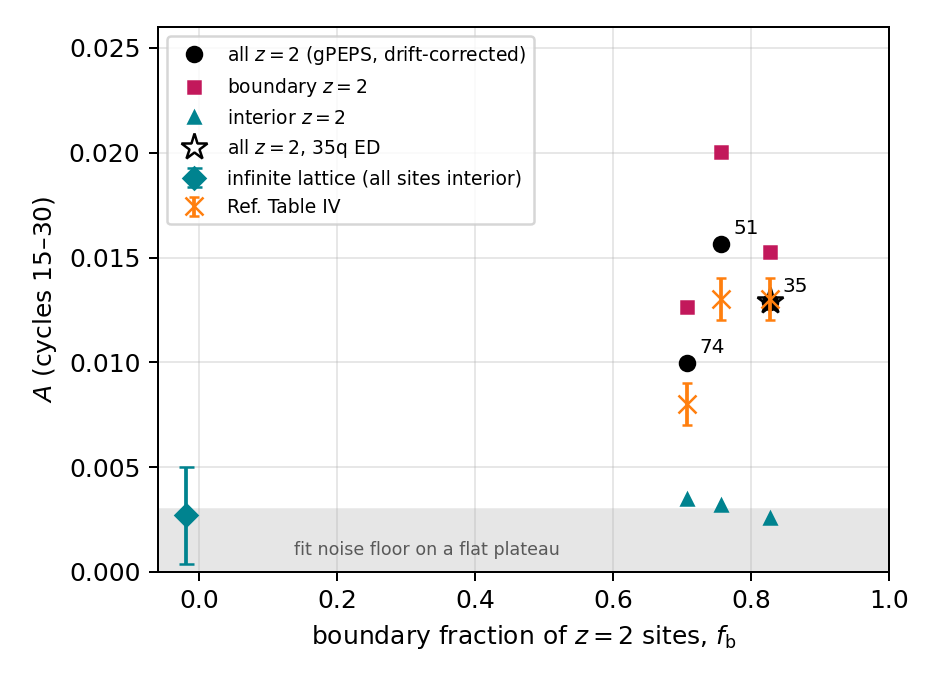}
\caption{\label{fig:siteclass}\label{fig:siteclass_fb}
\textbf{Boundary origin of the magnetization oscillations.}
Upper panels show the Fourier spectra of the detrended magnetization
for boundary spins with $z=2$ (black), interior spins with $z=2$
(teal), and junctions with $z=3$ (purple) on the 35-, 51-, and
74-qubit heavy-hex lattices. Circles denote drift-corrected gPEPS
results, crosses denote exact dynamics, and squares denote TDVP
results. The pronounced peak near a frequency of 0.21 per Floquet
cycle corresponds to the characteristic oscillation period of
approximately 4.8 cycles. The lower panel shows the oscillation
amplitudes extracted from time-domain fits over cycles 15--30 as
a function of the boundary fraction $f_{\mathrm b}$. Magenta squares,
teal triangles, and black circles denote the gPEPS amplitudes for
boundary, interior, and all $z=2$ spins, respectively. The star
denotes the exact result for $\Mz$ at 35 qubits, and orange crosses
indicate the corresponding reference amplitudes reported in
Table~IV of Ref.~\cite{QedmaFloquet2026}. The teal diamond represents
the infinite two-dimensional lattice, for which $f_{\mathrm b}=0$.
The shaded region indicates the estimated resolution of the
amplitude fit on a flat plateau.}
\end{figure*}

\subsection[Boundary origin of the magnetization oscillation]%
{Boundary origin of the\\magnetization oscillation}
\label{sec:results_boundary}

Leviatan \emph{et al.}~\cite{QedmaFloquet2026} observed enhanced
magnetization oscillations on a subset of boundary spins with two
neighbors, both of which also have coordination number $z=2$.
To investigate the role of the boundary more systematically, we
partition all $z=2$ spins into boundary and interior sites and
evaluate their magnetizations separately. This allows us to isolate
the influence of the position of a spin within the lattice while
keeping its coordination number fixed. We additionally analyze the
magnetization of junctions with $z=3$.

Given the periodic nature of the drive, we perform a Fourier
analysis of the detrended magnetization of each class of spins.
As shown in the upper panels of Fig.~\ref{fig:siteclass}, boundary
spins exhibit a pronounced peak at a frequency of approximately
0.21 per Floquet cycle, corresponding to an oscillation period of
approximately 4.8 cycles. No comparable peak is observed for
interior spins with the same coordination or for junctions with
$z=3$. This demonstrates that the coordination number alone cannot
account for the observed oscillatory response and identifies the
boundary spins as its predominant source. At 35 qubits, gPEPS
accurately reproduces the boundary peak obtained from exact dynamics.
At 51 and 74 qubits, both gPEPS and TDVP independently resolve the
same characteristic frequency.

To quantify the relative contributions of the different classes of
spins, we fit their magnetization over Floquet cycles 15--30 to a
slowly decaying exponential background superimposed with a cosine,
following the finite-size analysis of Leviatan
\emph{et al.}~\cite{QedmaFloquet2026}. In the exact 35-qubit dynamics,
the boundary spins exhibit an oscillation amplitude of
$(15.3\pm1.7)\times10^{-3}$. The corresponding amplitudes for
interior spins and junctions are $(2.9\pm1.8)\times10^{-3}$ and
$(3.6\pm1.7)\times10^{-3}$, respectively, both comparable to the
independently estimated resolution of the fitting procedure
(Appendix~\ref{app:siteclass}). Fixing the oscillation period to the
boundary value of 4.8 Floquet cycles further reduces the fitted
amplitude of the interior spins to $(1.8\pm1.9)\times10^{-3}$,
consistent with zero.

Before extending this analysis to larger systems, we assess the
accuracy of the site-resolved drift correction by comparing the
gPEPS results with exact dynamics at 35 qubits. The fitted
amplitudes agree to within $4\times10^{-4}$ for all three classes
of spins. Applying the same procedure to the larger lattices yields
boundary oscillation amplitudes of $(20.0\pm2.6)\times10^{-3}$ and
$(12.6\pm2.6)\times10^{-3}$ at 51 and 74 qubits, respectively.
In both systems, the oscillation amplitudes of interior spins and
junctions remain comparable to the resolution of the fit
(Table~\ref{tab:siteclass}), confirming the predominantly boundary
character of the oscillations across all three system sizes.

The contribution of boundary spins to $\Mz$ is determined by
the fraction $f_{\mathrm b}$ of spins with two neighbors that
lie on the boundary. As shown in the lower panel of
Fig.~\ref{fig:siteclass_fb}, this fraction decreases only
gradually with increasing system size, from 0.83 at 35 qubits
to 0.76 at 51 qubits and 0.71 at 74 qubits. Boundary spins
therefore retain a substantial weight in $\Mz$ even on the
largest experimental patch, explaining why the oscillations
remain pronounced as the system size increases. The oscillation
amplitudes extracted from our gPEPS simulations agree within
uncertainty with the corresponding values reported by Leviatan
\emph{et al.}~\cite{QedmaFloquet2026}.

The finite-size extrapolation of Leviatan
\emph{et al.}~\cite{QedmaFloquet2026} suggests that the magnetization
oscillations persist in the thermodynamic limit of heavy-hex ladders.
Our site-resolved analysis provides a natural explanation for this
observation. As the ladder grows in length at fixed width, a finite
fraction of the spins remains on its boundary, allowing the
oscillatory contribution to survive even in the limit of infinite
length. Whether the same oscillation persists when the boundary
fraction vanishes can be investigated directly by comparing the
infinite ladder with the infinite two-dimensional heavy-hex lattice.

\begin{figure*}[!t]
\centering
\includegraphics[width=0.62\textwidth]{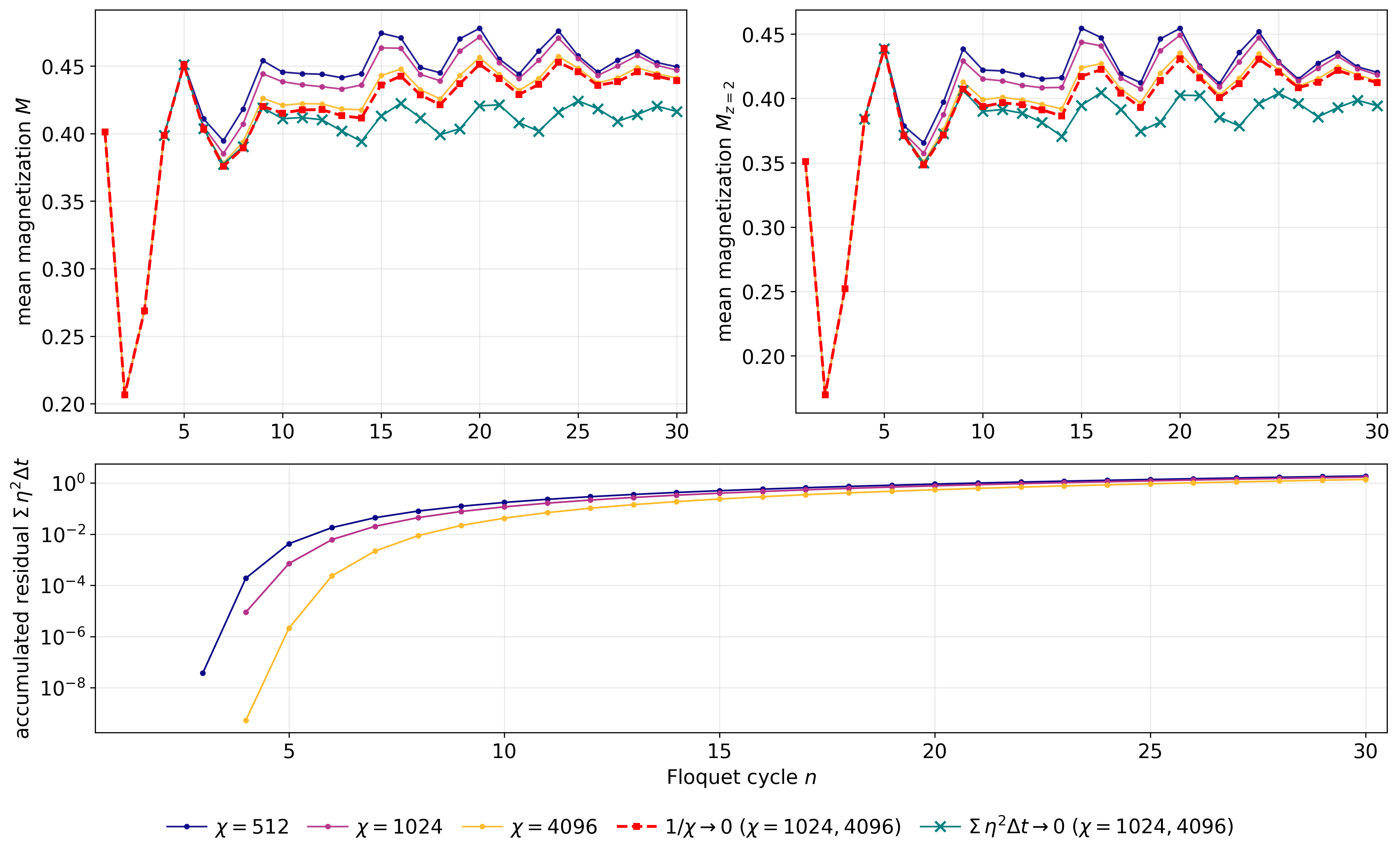}\\[1ex]
\includegraphics[width=0.9\textwidth]
{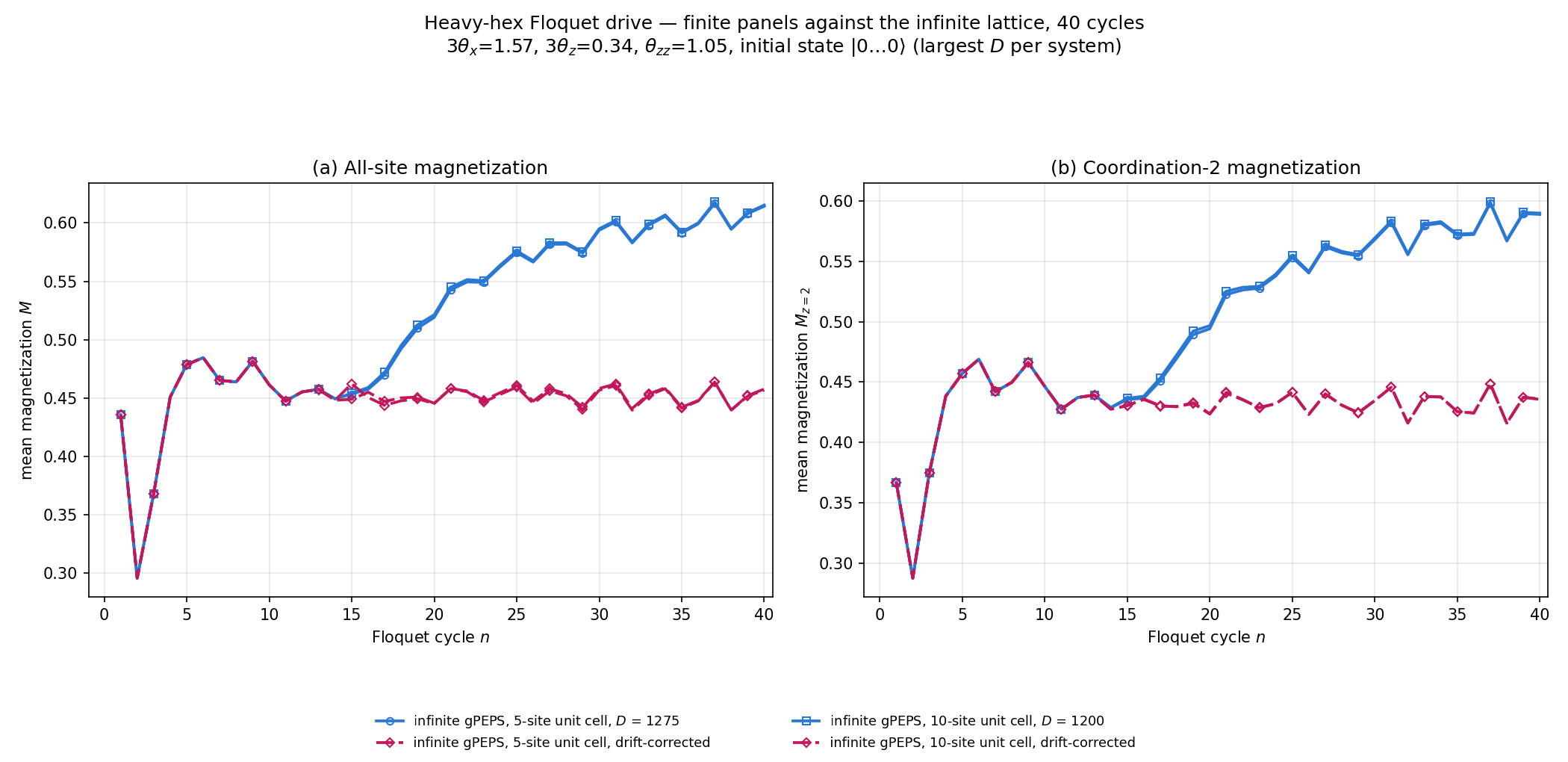}
\caption{\label{fig:dcINF}\label{fig:ladderINF}
\textbf{Magnetization dynamics in the two thermodynamic limits of the
heavy-hex lattice.} The top panels show the mean magnetization $M$
(left) and the magnetization $\Mz$ of spins with two neighbors (right)
on the infinitely long heavy-hex ladder, obtained using iTDVP with a
23-site unit cell. Results are shown for bond dimensions $\chi=512$,
$1024$, and $4096$, together with extrapolations to vanishing inverse
bond dimension (red dashed lines) and vanishing accumulated squared
projection residual (teal crosses). The middle panel shows the
accumulated squared projection residual as a function of the Floquet
cycle. The bottom panels show the corresponding magnetizations on the
infinite two-dimensional heavy-hex lattice, obtained using gPEPS with
five- and ten-site unit cells at bond dimensions $D=1275$ and $D=1200$,
respectively. Blue and magenta curves denote the raw and drift-corrected
gPEPS results, respectively. The characteristic 4.8-cycle oscillation
persists on the infinite ladder. In the two-dimensional bulk, we detect
no oscillation at that period above the fitting resolution.}
\end{figure*}

\subsection{Thermodynamic limits}
\label{sec:results_ipeps}

To determine whether the observed magnetization oscillations survive
in the two-dimensional bulk, we directly simulate the Floquet dynamics
of an infinitely long heavy-hex ladder of fixed width and an infinite
two-dimensional heavy-hex lattice (Fig.~\ref{fig:infinite_geometries}).
While the former retains a finite fraction of boundary spins, the
latter consists entirely of bulk sites.

\paragraph{Infinite ladder.}
We simulate the Floquet dynamics of the infinitely long heavy-hex
ladder using the infinite-system time-dependent variational principle
(iTDVP) with a 23-site unit cell (Fig.~\ref{fig:infinite_geometries}(a)).
As described in Appendix~\ref{sec:methods_itdvp}, we extrapolate the
magnetization to vanishing accumulated projection residual. Our
simulations reveal persistent magnetization oscillations with a period
of approximately 4.8 Floquet cycles, in agreement with the characteristic
period observed on the finite lattices (Fig.~\ref{fig:ladderINF}, top).
This provides direct numerical evidence that the oscillations survive
in the thermodynamic limit of heavy-hex ladders.

The persistence of the oscillations can be understood from the geometry
of the infinite ladder. Of the seventeen spins with two neighbors in
each unit cell, ten lie on the boundary, corresponding to a boundary
fraction $f_{\mathrm b}=10/17\simeq0.59$. Assuming that the boundary
spins retain oscillation amplitudes comparable to those obtained on
the finite lattices, their contribution to $\Mz$ yields an estimated
oscillation amplitude of $(0.7\text{--}1.2)\times10^{-2}$. This estimate
is consistent with the asymptotic amplitude of $9.6\times10^{-3}$
obtained by Leviatan \emph{et al.}~\cite{QedmaFloquet2026} from their
finite-size extrapolation.

\paragraph{Infinite two-dimensional lattice.}
To investigate the bulk dynamics in the absence of boundaries, we
employ infinite gPEPS with five- and ten-site unit cells
(Fig.~\ref{fig:infinite_geometries}(b)), reaching bond dimensions of
$D=1275$ and $D=1200$, respectively. The use of two different unit
cells allows us to assess the sensitivity of the results to the
imposed translational symmetry. After drift correction, both
simulations yield nearly identical prethermal plateaus, with the
time-averaged magnetizations over Floquet cycles 22--40 agreeing to
within $10^{-3}$ for both $M=0.452$ and $\Mz=0.432$
(Fig.~\ref{fig:dcINF}, bottom).

To determine whether the characteristic oscillation observed on the
finite lattices and the infinite ladder persists in the two-dimensional
bulk, we fit $\Mz$ over Floquet cycles 15--30 using the same procedure
as in Section~\ref{sec:results_boundary}. The extracted oscillation
amplitude of $(2.7\pm2.3)\times10^{-3}$ is consistent with zero and
lies within the estimated resolution of the fitting procedure
(Appendix~\ref{app:siteclass}). An oscillation with an amplitude
comparable to that inferred for the infinite ladder would have been
detectable within this time window.

At late times, both unit cells exhibit fluctuations that are already
present in the raw gPEPS simulations. Over cycles 22--40, their
dominant Fourier component corresponds to a period of approximately
3.2 Floquet cycles (Appendix~\ref{app:siteclass}), distinct from the
4.8-cycle period observed on the finite lattices and the infinite
ladder. Taken together, our site-resolved analysis and infinite-system
simulations suggest that the prethermal plateau is a bulk property
of the driven heavy-hex Ising magnet, whereas the long-lived
magnetization oscillations with a period of approximately 4.8 Floquet
cycles originate predominantly from the boundary.

\subsection{Computational resources}
\label{sec:results_cost}

\begin{table}[!htb]
\centering
\footnotesize
\setlength{\tabcolsep}{1.25pt}
\begin{tabular}{@{}llll@{}}
\toprule
Method & Reach & Resource & Time \\
\midrule
\multicolumn{4}{@{}l}{\emph{This work, 51 qubits}} \\
gPEPS, $D=1000$ & cycle 40 & 1 GPU & 56 min \\
gPEPS, 26 values of $D$ & cycle 40 & 1 GPU/run & 9.0 GPU-h \\
TDVP, $\chi=4096$ & cycle 40 & 1 GPU & --- \\
\multicolumn{4}{@{}l}{\emph{This work, 74 qubits}} \\
gPEPS, $D=875$ & cycle 40 & 1 GPU & 57 min \\
\midrule
\multicolumn{4}{@{}l}{\emph{Ref.~\cite{QedmaFloquet2026}, 51 qubits}} \\
Unbiased estimator & cycle 16 & QPU & 6.8 h \\
Zero-noise extrapolation & cycle 30 & QPU & 9.6 h \\
PEPS-BP, $D=700$ & cycle 12 & 90 vCPUs & 600 h \\
TDVP, $\chi=8192$ & cycle 7 & 4 GPUs & 48.4 h \\
\bottomrule
\end{tabular}
\caption{\textbf{Computational resources for the simulation of
prethermal Floquet dynamics.} For our tensor-network simulations,
``Reach'' denotes the simulated evolution depth. The complete gPEPS
series includes all bond dimensions used for extrapolation and drift
correction. Times are wall-clock times for individual simulations,
cumulative GPU-hours for the complete gPEPS series, and quantum
processor time for the experimental protocols. Section~\ref{sec:results_cost}
reports the measured time per Floquet cycle for TDVP at our largest
bond dimension. The resource estimates and reliable simulation depths
for the previous classical benchmarks are taken from Leviatan
\emph{et al.}~\cite{QedmaFloquet2026}.}
\label{tab:cost}
\end{table}

To quantify the resources required to follow the late-cycle magnetization,
we report both the runtime of the largest gPEPS simulation and the total
GPU time for the series of bond dimensions used in the drift correction
(Table~\ref{tab:cost}). On the 51-qubit patch, the
$D=1000$ run reaches cycle 30 in
37 minutes and cycle 40 in
56 minutes on a single NVIDIA
B300 GPU. Once the bond dimension reaches its cap,
around cycle 12, each additional Floquet cycle takes
approximately 1.9 minutes (Fig.~\ref{fig:cost_qpu}).
The truncation error continues to accumulate over this interval. The
full set of 26 runs with $D$ ranging from
50 to 1000, used to correct the
resulting drift, requires 6.0 GPU-hours through cycle
30 and 9.0 GPU-hours through cycle
40.

The two tensor-network methods differ in their demands on runtime and
memory. The largest gPEPS runs use 241~GB at
51 qubits and 226~GB at
74 qubits, where the $D=875$
simulation reaches cycle 40 in 57
minutes on a single B300. TDVP uses less memory but
requires several time steps within each Floquet layer. At
51 qubits, a representative calculation with
$\chi=4096$ and $\Delta t=0.2$ takes
approximately one hour per cycle on a
single H200 GPU, with peak memory below
64~GB (Figs.~\ref{fig:cost51} and~\ref{fig:costTDVP}).
For comparison, Leviatan \emph{et al.}~\cite{QedmaFloquet2026} report
600 hours on 90 virtual CPU cores for
their $D=700$ PEPS-BP calculation and
48.4 hours on four GPUs for TDVP at
$\chi=8192$.

For the 51-qubit experiment, Leviatan \emph{et al.}
report 6.8 hours of quantum processor time for the
unbiased estimator through cycle 16 and
9.6 hours for zero-noise extrapolation through cycle
30, for a combined 16.4 QPU-hours.
These times correspond to the reported statistical precision at each
cycle and include device characterization shared across batches of
circuits (Fig.~\ref{fig:cost_qpu} and Appendix~\ref{app:cost}). At the
common depth of 30 cycles, the drift-corrected gPEPS
calculation thus uses 6.0 GPU-hours, while the
quantum estimator that reaches this depth uses 9.6
QPU-hours. Extending the gPEPS estimate by a further ten
cycles requires an additional 3.0 GPU-hours.
The late-cycle dynamics are therefore accessible with a few
GPU-hours on a single GPU.

\section{Discussion}
\label{sec:discussion}

Our simulations show that the prethermal Floquet dynamics measured by
Leviatan \emph{et al.}~\cite{QedmaFloquet2026} lie within the reach of
classical tensor-network methods. Both gPEPS and TDVP reproduce the
experimentally observed magnetization oscillations and extend the
accessible dynamics by ten Floquet cycles at 51 qubits and thirteen at
74 qubits, more than three times the depth of the previous classical
benchmark. At 74 qubits, the agreement with the measurements shows
larger scatter than at 51 qubits
(Section~\ref{sec:results_7174}). Our results therefore overturn the reported quantum advantage
in computational reach for this magnetization benchmark at the drive
parameters considered here.

The ability to resolve these oscillations at late Floquet cycles relies
on three tools introduced in this work. The two gPEPS tools exploit
the distinct sensitivity of the slowly varying and oscillatory
components of the magnetization to tensor-network truncation. For the
51-qubit lattice, extrapolating the gPEPS magnetization to vanishing
accumulated discarded weight extends the range of reliable estimates
from cycle 15 to cycle 21. At later cycles, the raw magnetizations
obtained at different bond dimensions can differ by as much as $0.1$,
while their oscillatory components agree to within
$(1\text{--}2)\times10^{-3}$. This separation allows us to correct the
slow truncation-induced drift while preserving the physical oscillations.
Independently, extrapolating the TDVP magnetization to vanishing
accumulated projection residual substantially reduces the systematic
bias associated with finite bond dimensions. All three procedures are
calibrated against exact dynamics at 35 qubits and applied to the larger
lattices without further adjustment. The agreement between these two
approaches, despite their different tensor-network representations and
sources of numerical error, provides strong evidence for the reliability
of the predicted oscillatory dynamics beyond the experimentally
accessible time window.

Our GPU implementation of gPEPS allows us to reach bond dimensions as
large as $D=1275$ on the infinite heavy-hex lattice, to our knowledge
the largest bond dimension reported for PEPS simulations of
heavy-hex dynamics. For the dynamics and observables considered here,
we find that the approximate environment provided by the simple-update
algorithm is sufficient to accurately capture the magnetization dynamics
without the additional computational overhead of explicit re-gauging
through belief propagation. At both matched bond dimensions, $D=512$
and $D=700$, our gPEPS simulations yield root-mean-square deviations
from the reference magnetization that are smaller by a factor of two to
three than those of the previously reported PEPS-BP
simulations~\cite{QedmaFloquet2026}. These results demonstrate that
explicit belief propagation is unnecessary for achieving the accuracy
reported here.

The computational resources required to achieve this accuracy are
modest. For the 51-qubit lattice, the complete set of gPEPS simulations
required for drift correction takes 6.0 GPU-hours to
reach 30 Floquet cycles, compared with the 9.6
QPU-hours reported for the corresponding error-mitigated quantum
experiment~\cite{QedmaFloquet2026}. Extending the simulations to
40 Floquet cycles requires only an additional 3.0
GPU-hours. Furthermore, the independence of the simulations at different
bond dimensions allows the total wall-clock time to be substantially
reduced through parallel execution.

Our simulations also address a physical question.
The long-lived magnetization oscillations observed by Leviatan
\emph{et al.}~\cite{QedmaFloquet2026} raise an important question about
the prethermal dynamics of the driven heavy-hex Ising magnet. To what
extent do these oscillations reflect the intrinsic dynamics of the
two-dimensional bulk, and how much of the observed response originates
from the boundary? The experimental observation of enhanced oscillations
on a subset of boundary spins provided an initial indication of their
spatial origin. Our site-resolved simulations establish that the
oscillations originate predominantly from boundary spins with two
neighbors. In the exact 35-qubit dynamics, these spins exhibit pronounced
oscillations with a period of approximately 4.8 Floquet cycles, whereas
interior spins with the same coordination exhibit no comparable response
at this period. We observe the same spatial dependence on the 51- and
74-qubit lattices, demonstrating that the coordination number alone
cannot account for the oscillatory behavior. Moreover, the fraction of
spins with two neighbors that lie on the boundary decreases only
gradually, from 0.83 at 35 qubits to 0.71 at 74 qubits, explaining why
the oscillations remain pronounced even on the largest experimental
lattice.

Our simulations of the two thermodynamic limits provide a natural
interpretation of the finite-size extrapolation reported by Leviatan
\emph{et al.}~\cite{QedmaFloquet2026}. Increasing the length of a
heavy-hex ladder at fixed width preserves a finite fraction of boundary
spins. Indeed, even on the infinitely long ladder, ten of the seventeen
spins with two neighbors in each unit cell lie along its edges. Our
iTDVP simulations directly resolve the characteristic 4.8-cycle
oscillation in this limit. Weighting the boundary oscillation amplitudes
obtained on the finite lattices by the corresponding boundary fraction
yields an estimated amplitude of $(0.7\text{--}1.2)\times10^{-2}$,
consistent with the asymptotic value of $9.6\times10^{-3}$ inferred
from the finite-size extrapolation of Leviatan \emph{et al.} In the
two-dimensional thermodynamic limit, where both spatial dimensions grow
without bound and the boundary fraction vanishes, our infinite gPEPS
simulations reveal a persistent prethermal plateau but no detectable
oscillation at the characteristic period of the finite lattices. An
oscillation with an amplitude comparable to that inferred for the
infinite ladder would have been detectable within our simulation
window. These results suggest that the prethermal plateau is an
intrinsic bulk property of the driven heavy-hex Ising magnet, whereas
the long-lived magnetization oscillations arise predominantly from its
boundary.

\textbf{Note added.}---While finalizing this manuscript, we became aware of two
recent preprints that also address the classical simulation of the experiment
of Ref.~\cite{QedmaFloquet2026}. Rudolph and Holmes~\cite{Rudolph2026Markov}
introduce Patchwork Propagation, which evolves overlapping reduced density
matrices and reconstructs missing correlations from neighboring patches, and use
it to reproduce the 51-qubit magnetization over the 30 Floquet cycles of the
experiment. Wang, Wei, and Li~\cite{Wang2026Classical} predict the late-cycle
magnetization and two-point correlators from a Gibbs state of a quasi-conserved
effective Hamiltonian, and reproduce the oscillations with exact dynamics of
patches of up to 34 qubits.
Our work was carried
out independently and is complementary. We simulate the full 51- and 74-qubit
lattices with tensor networks, without restricting the dynamics to patches,
follow the dynamics to 40 Floquet cycles, and address the infinite ladder and
the infinite two-dimensional lattice directly. Where the studies overlap, the
conclusions agree: the boundary origin of the oscillations reported in
Ref.~\cite{Wang2026Classical} is consistent with our site-resolved analysis, and
their ladder amplitude is consistent with our estimate of
$(0.7$--$1.2)\times10^{-2}$. Both preprints note that the tensor-network
simulations reported so far did not resolve the late-cycle oscillations. Our
results show that tensor networks can resolve them once finite-bond-dimension
effects are corrected.

\section*{Acknowledgments}

We gratefully acknowledge Multiverse Computing for providing the
computational resources used in this work. The tensor-network
simulations were performed using the \swname{Multiverse Entropy}
library. R.O.\ and S.S.J.\ also acknowledge institutional support
from the Donostia International Physics Center (DIPC).

\noindent\textbf{Author contributions.}
R.O.\ and S.S.J.\ conceived and directed the project. S.S.J., R.R., and
A.K.\ developed the algorithm. R.R., A.K., S.S.J., and S.S.\ designed
the numerical experiments and analyzed the data. All authors contributed
to writing the manuscript.

\noindent\textbf{Funding.}
Multiverse Computing provided all funding for this work.

\noindent\textbf{Competing interests.}
The authors declare no competing interests.

\noindent\textbf{Data, code, and materials availability.}
The data and other materials used in this study are available from the
corresponding author upon reasonable request, subject to institutional
and commercial constraints. The simulation code is proprietary to
Multiverse Computing and is not publicly available.

\FloatBarrier%
\bibliographystyle{ieeetr}
\bibliography{floquet_heavyhex}

\begin{thebibliography}{10}

\bibitem{Kuwahara2016}
T.~Kuwahara, T.~Mori, and K.~Saito, ``{Floquet--Magnus} theory and generic
  transient dynamics in periodically driven many-body quantum systems,'' {\em
  Ann. Phys.}, vol.~367, pp.~96--124, 2016.

\bibitem{Abanin2017}
D.~A. Abanin, W.~De~Roeck, W.~W. Ho, and F.~Huveneers, ``Effective
  {Hamiltonians}, prethermalization, and slow energy absorption in periodically
  driven many-body systems,'' {\em Phys. Rev. B}, vol.~95, p.~014112, 2017.

\bibitem{Else2017}
D.~V. Else, B.~Bauer, and C.~Nayak, ``Prethermal phases of matter protected by
  time-translation symmetry,'' {\em Phys. Rev. X}, vol.~7, p.~011026, 2017.

\bibitem{IBMkickedisingNat2023}
Y.~Kim, A.~Eddins, S.~Anand, K.~X. Wei, E.~van~den Berg, S.~Rosenblatt,
  H.~Nayfeh, Y.~Wu, M.~Zaletel, K.~Temme, and A.~Kandala, ``Evidence for the
  utility of quantum computing before fault tolerance,'' {\em Nature},
  vol.~618, pp.~500--505, 2023.

\bibitem{TindallBPPRX2024}
J.~Tindall, M.~Fishman, E.~M. Stoudenmire, and D.~Sels, ``Efficient tensor
  network simulation of {IBM}'s {Eagle} kicked {Ising} experiment,'' {\em PRX
  Quantum}, vol.~5, p.~010308, 2024.
\newblock arXiv:2306.14887.

\bibitem{PatragPEPS2024}
S.~Patra, S.~S. Jahromi, S.~Singh, and R.~Or{\'u}s, ``Efficient tensor network
  simulation of {IBM}'s largest quantum processors,'' {\em Phys. Rev.
  Research}, vol.~6, p.~013326, 2024.
\newblock arXiv:2309.15642.

\bibitem{ZalatelMPOIBM2023}
S.~Anand, K.~Temme, A.~Kandala, and M.~Zaletel, ``Classical benchmarking of
  zero noise extrapolation beyond the exactly-verifiable regime,'' {\em arXiv
  preprint}, 2023.
\newblock arXiv:2306.17839.

\bibitem{XiangPEPOIBM2023}
H.-J. Liao, K.~Wang, Z.-S. Zhou, P.~Zhang, and T.~Xiang, ``Simulation of
  {IBM}'s kicked {Ising} experiment with projected entangled pair operator,''
  {\em arXiv preprint}, 2023.
\newblock arXiv:2308.03082.

\bibitem{Begusic2024}
T.~Begu{\v{s}}i{\'c}, J.~Gray, and G.~K.-L. Chan, ``Fast and converged
  classical simulations of evidence for the utility of quantum computing before
  fault tolerance,'' {\em Sci. Adv.}, vol.~10, p.~eadk4321, 2024.
\newblock arXiv:2308.05077.

\bibitem{KshetrimayumQadvantagereview}
A.~Kshetrimayum, S.~S. Jahromi, S.~Singh, and R.~Orús, ``Quantum advantage: a
  tensor network perspective,'' {\em arXiv:2603.18825}, 2026.

\bibitem{rausch2026qctrl}
R.~Rausch, S.~Singh, S.~S. Jahromi, A.~Kshetrimayum, and R.~Orus, ``Pushing the
  classical frontier of 1d fermi-hubbard quench dynamics beyond current quantum
  simulations,'' {\em arXiv:2606.04771}, 2026.

\bibitem{QedmaFloquet2026}
E.~Leviatan, T.~Watad, R.~Perry, L.~Broers, M.~Z. Mullath, O.~Alberton,
  I.~Arad, Y.~Atia, E.~Bairey, S.~Barkan, M.~Ben~Dov, A.~Berkovitch, E.~van~den
  Berg, I.~Cohen, O.~Golan, I.~Gurwich, A.~Haber, B.~A. Katzir, O.~Kenneth,
  R.~Levi, Y.~Y. Lifshitz, Y.~Lukovsky, R.~Melcer, A.~Meyer, B.~Muratov,
  A.~Panahi, G.~Schul, T.~Shnaider, M.~Shutman, A.~Seif, T.~Shirakawa,
  A.~Sinay, V.~P. Su, H.~Tepanyan, O.~Trebitch, A.~Zubida, D.~Aharonov,
  H.~Gharibyan, A.~Kandala, S.~Yunoki, and N.~H. Lindner, ``Resolving structure
  in prethermal {Floquet} dynamics with precision quantum computation,'' {\em
  arXiv preprint}, 2026.
\newblock arXiv:2607.24937 [quant-ph].

\bibitem{QESEM2025}
D.~Aharonov, O.~Alberton, I.~Arad, Y.~Atia, E.~Bairey, {\em et~al.}, ``Reliable
  high-accuracy error mitigation for utility-scale quantum circuits,'' {\em
  arXiv preprint}, 2025.
\newblock arXiv:2508.10997 [quant-ph].

\bibitem{HeuristicTEBD2026}
S.~Mandr{\`a}, B.~Ware, N.~Astrakhantsev, S.~Isakov, B.~Villalonga,
  T.~Westerhout, and K.~Kechedzhi, ``A heuristic for matrix product state
  simulation of out-of-equilibrium dynamics of two-dimensional quantum spin
  systems,'' {\em arXiv preprint}, 2025.
\newblock arXiv:2511.23438; doi:10.1103/qq2m-v44w.

\bibitem{Verstraete2004}
F.~Verstraete and J.~I. Cirac, ``Renormalization algorithms for quantum-many
  body systems in two and higher dimensions,'' {\em arXiv preprint}, 2004.
\newblock arXiv:cond-mat/0407066.

\bibitem{JahromiOrus2019}
S.~S. Jahromi and R.~Or{\'u}s, ``Universal tensor-network algorithm for any
  infinite lattice,'' {\em Phys. Rev. B}, vol.~99, p.~195105, 2019.

\bibitem{Haegeman2011}
J.~Haegeman, J.~I. Cirac, T.~J. Osborne, I.~Pi{\v{z}}orn, H.~Verschelde, and
  F.~Verstraete, ``Time-dependent variational principle for quantum lattices,''
  {\em Phys. Rev. Lett.}, vol.~107, p.~070601, 2011.

\bibitem{Haegeman2016}
J.~Haegeman, C.~Lubich, I.~Oseledets, B.~Vandereycken, and F.~Verstraete,
  ``Unifying time evolution and optimization with matrix product states,'' {\em
  Phys. Rev. B}, vol.~94, p.~165116, 2016.

\bibitem{Paeckel2019}
S.~Paeckel, T.~K{\"o}hler, A.~Swoboda, S.~R. Manmana, U.~Schollw{\"o}ck, and
  C.~Hubig, ``Time-evolution methods for matrix-product states,'' {\em Ann.
  Phys.}, vol.~411, p.~167998, 2019.

\bibitem{Jiang2008}
H.~C. Jiang, Z.~Y. Weng, and T.~Xiang, ``Accurate determination of tensor
  network state of quantum lattice models in two dimensions,'' {\em Phys. Rev.
  Lett.}, vol.~101, p.~090603, 2008.

\bibitem{TindallBP2023}
J.~Tindall and M.~Fishman, ``Gauging tensor networks with belief propagation,''
  {\em SciPost Phys.}, vol.~15, p.~222, 2023.

\bibitem{Rudolph2026Markov}
M.~S. Rudolph and Z.~Holmes, ``Exploiting system geometry and spatial
  {M}arkovianity to simulate quantum circuits,'' Dec. 2026.

\bibitem{Wang2026Classical}
Y.~Wang, X.-Y. Wei, and Q.~Li, ``Classical reproduction of quantum advantage
  experiments on thermalizing many-body dynamics,'' Dec. 2026.

\bibitem{OsborneMpITDVP}
J.~Osborne, ``{mp-itdvp}: Infinite-system {TDVP} in the {Matrix Product
  Toolkit}.'' \url{https://mptoolkit.qusim.net/Tools/MpITdvp}, 2023.
\newblock Software and algorithm documentation.

\bibitem{pepsbp}
R.~Alkabetz and I.~Arad, ``Tensor networks contraction and the belief
  propagation algorithm,'' {\em Phys. Rev. Research}, vol.~3, p.~023073, 2021.

\bibitem{Corboz2016}
P.~Corboz, ``Improved energy extrapolation with infinite projected
  entangled-pair states applied to the two-dimensional {Hubbard} model,'' {\em
  Phys. Rev. B}, vol.~93, p.~045116, 2016.

\bibitem{Hubig2018}
C.~Hubig, J.~Haegeman, and U.~Schollw{\"o}ck, ``Error estimates for
  extrapolations with matrix-product states,'' {\em Phys. Rev. B}, vol.~97,
  p.~045125, 2018.

\bibitem{NonZeroNoise2025}
A.~P. Thompson, A.~Soeteman, C.~Cade, and I.~Niesen, ``Non-zero noise
  extrapolation: accurately simulating noisy quantum circuits with tensor
  networks,'' {\em arXiv preprint}, 2025.
\newblock arXiv:2501.13237.

\bibitem{Whittaker1923}
E.~T. Whittaker, ``On a new method of graduation,'' {\em Proc. Edinburgh Math.
  Soc.}, vol.~41, pp.~63--75, 1923.

\bibitem{HodrickPrescott1997}
R.~J. Hodrick and E.~C. Prescott, ``Postwar {U.S.} business cycles: an
  empirical investigation,'' {\em J. Money, Credit and Banking}, vol.~29,
  pp.~1--16, 1997.

\bibitem{Stumpe2012}
M.~C. Stumpe, J.~C. Smith, J.~E. Van~Cleve, J.~D. Twicken, T.~S. Barclay, {\em
  et~al.}, ``{Kepler} presearch data conditioning {I}: architecture and
  algorithms for error correction in {Kepler} light curves,'' {\em Publ.
  Astron. Soc. Pac.}, vol.~124, pp.~985--999, 2012.

\end{thebibliography}

\appendix
\renewcommand{\thesection}{\Alph{section}}
\renewcommand{\thesubsection}{\Alph{section}.\arabic{subsection}}
\twocolumn[\begin{@twocolumnfalse}
{\pdfbookmark[0]{Supplementary Materials}{supplementary-materials}}
\begin{center}
{\large\itshape Supplementary Materials for\par}
\vspace{0.6em}
\begin{minipage}{0.64\textwidth}
\centering\LARGE\PaperTitle\par
\end{minipage}\par
\vspace{1em}
\PaperAuthors\par
\end{center}
\begin{quote}
These supplementary materials accompany our study of prethermal Floquet
dynamics on the heavy-hex lattice. We detail the lattice geometries and
tensor-network methods, test our finite-bond-dimension corrections against
exact dynamics on 35 qubits, and quantify how boundary and interior spins
contribute to the magnetization oscillation. We also report the resources
used in the simulations and experiments.
\end{quote}
\vspace{1ex}
\end{@twocolumnfalse}]
\renewcommand{\thetable}{A\arabic{table}}
\renewcommand{\thefigure}{A\arabic{figure}}
\setcounter{table}{0}\setcounter{figure}{0}
\renewcommand{\theHtable}{A\arabic{table}}
\renewcommand{\theHfigure}{A\arabic{figure}}
\renewcommand{\theHsection}{A\Alph{section}}
\renewcommand{\theHsubsection}{A\Alph{section}.\arabic{subsection}}

\section[Lattice geometries and unit cells]{Lattice geometries\\and unit cells}
\label{app:geometries}

The heavy-hex lattice is obtained by placing an additional spin on
each bond of a honeycomb lattice. In the infinite two-dimensional
lattice, the original honeycomb sites have three nearest neighbors
($z=3$), and the additional sites have two ($z=2$). On the finite
patches, we further distinguish two-coordinated sites on the boundary
from those in the interior. This distinction allows us to quantify
the contribution of boundary spins to the magnetization oscillation
studied in Sec.~\ref{sec:results_boundary}.

\subsection{Finite heavy-hex lattices}
\label{app:finite_geometries}

\begin{figure*}[!t]
\centering
\includegraphics[width=0.95\textwidth]{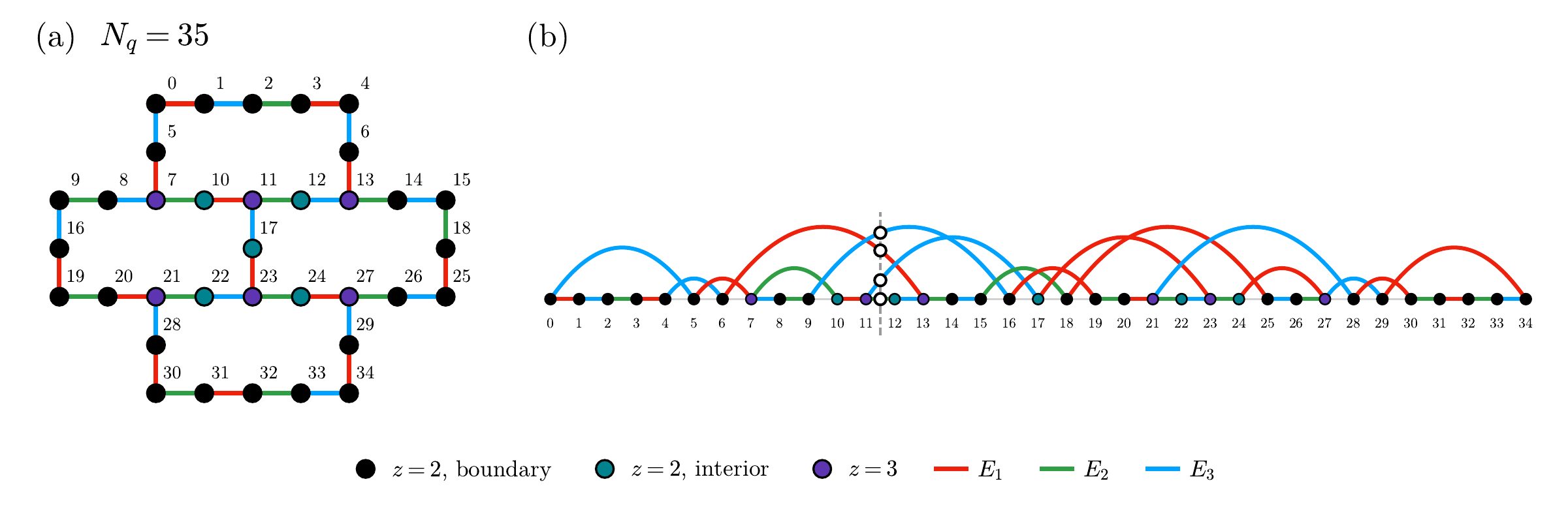}
\caption{\textbf{Site ordering of the matrix-product state on the
35-qubit lattice.} (a) The 35-qubit lattice with the numbered site
ordering of the matrix-product state. Sites and bonds are colored as
in Fig.~\ref{fig:geometries}(a). (b) The same lattice mapped onto a chain. At most four bonds
cross any cut (white circles along the dashed line). The 51- and
74-qubit lattices are ordered analogously.}
\label{fig:mps_mapping}
\end{figure*}

We consider three finite patches of the heavy-hex lattice with
$\Nq=35$, $51$, and $74$ qubits, shown in
\mbox{Fig.~\ref{fig:geometries}}. The 51- and 74-qubit patches
correspond to the geometries studied experimentally by Leviatan
\emph{et al.}~\cite{QedmaFloquet2026}. The 35-qubit patch provides
a smaller realization of the same geometry for which exact time
evolution remains computationally feasible. All three patches have
open boundary conditions and form ladders with a maximum width of
two hexagonal plaquettes.

For each geometry, we partition the set of nearest-neighbor bonds
$E$ into three disjoint subsets $E_1$, $E_2$, and $E_3$, indicated
by different colors in \mbox{Fig.~\ref{fig:geometries}}. No two bonds
in the same subset share a site, so all two-spin gates within each
layer of the Floquet evolution in Eq.~\eqref{eq:UF} can be applied
in parallel.

For the matrix-product-state simulations, we map each finite lattice
onto a one-dimensional chain following a site ordering
illustrated for the 35-qubit patch in
\mbox{Fig.~\ref{fig:mps_mapping}(a)}. For the 35-qubit patch, at most
four lattice bonds cross any cut between consecutive sites of the
chain (Fig.~\ref{fig:mps_mapping}(b)). The limited transverse extent
of these geometries makes them particularly amenable to
matrix-product-state simulations.

To quantify the contribution of boundary spins to $\Mz$, we denote
the numbers of two-coordinated boundary and interior sites by
$N_{\mathrm b}$ and $N_{\mathrm i}$, respectively, and define the
boundary fraction
\begin{equation}
f_{\mathrm b} = \frac{N_{\mathrm b}}{N_{\mathrm b}+N_{\mathrm i}}.
\label{eq:boundary_fraction}
\end{equation}
Table~\ref{tab:geometries} summarizes the geometrical properties of
the finite patches. As the system size increases from 35 to 74
qubits, the boundary fraction decreases only from 0.83 to 0.71,
reflecting the fixed transverse width of the ladders.

\begin{table}[!htb]
\centering
\small
\begin{tabular*}{\columnwidth}{@{\extracolsep{\fill}}rrrrrrr@{}}
\toprule
$\Nq$ & $N_p$ & $|E|$ & $N_{\mathrm b}$ & $N_{\mathrm i}$ &
$N_3$ & $f_{\mathrm b}$ \\
\midrule
35 & 4 & 38 & 24 &  5 &  6 & 0.83 \\
51 & 6 & 56 & 31 & 10 & 10 & 0.76 \\
74 & 9 & 82 & 41 & 17 & 16 & 0.71 \\
\bottomrule
\end{tabular*}
\caption{\textbf{Geometry of the finite heavy-hex lattices.}
$\Nq$, $N_p$, and $|E|$ denote the numbers of qubits, hexagonal
plaquettes, and bonds, respectively. Among spins with two neighbors,
$N_{\mathrm b}$ counts boundary sites and $N_{\mathrm i}$ counts
interior sites. $N_3$ counts junctions with three neighbors.
The fraction $f_{\mathrm b}$ of $z=2$ spins on the boundary is
defined in Eq.~\eqref{eq:boundary_fraction}.}
\label{tab:geometries}
\end{table}

\subsection{Infinite heavy-hex ladder}
\label{app:infinite_ladder}

To access the thermodynamic limit of the experimental geometries,
we extend the heavy-hex ladder along its longitudinal direction
while keeping its transverse width fixed. The resulting infinite
ladder is translationally invariant along its length and retains
open boundaries in the transverse direction.

\begin{figure*}[!t]
\centering
\includegraphics[width=0.9\textwidth]{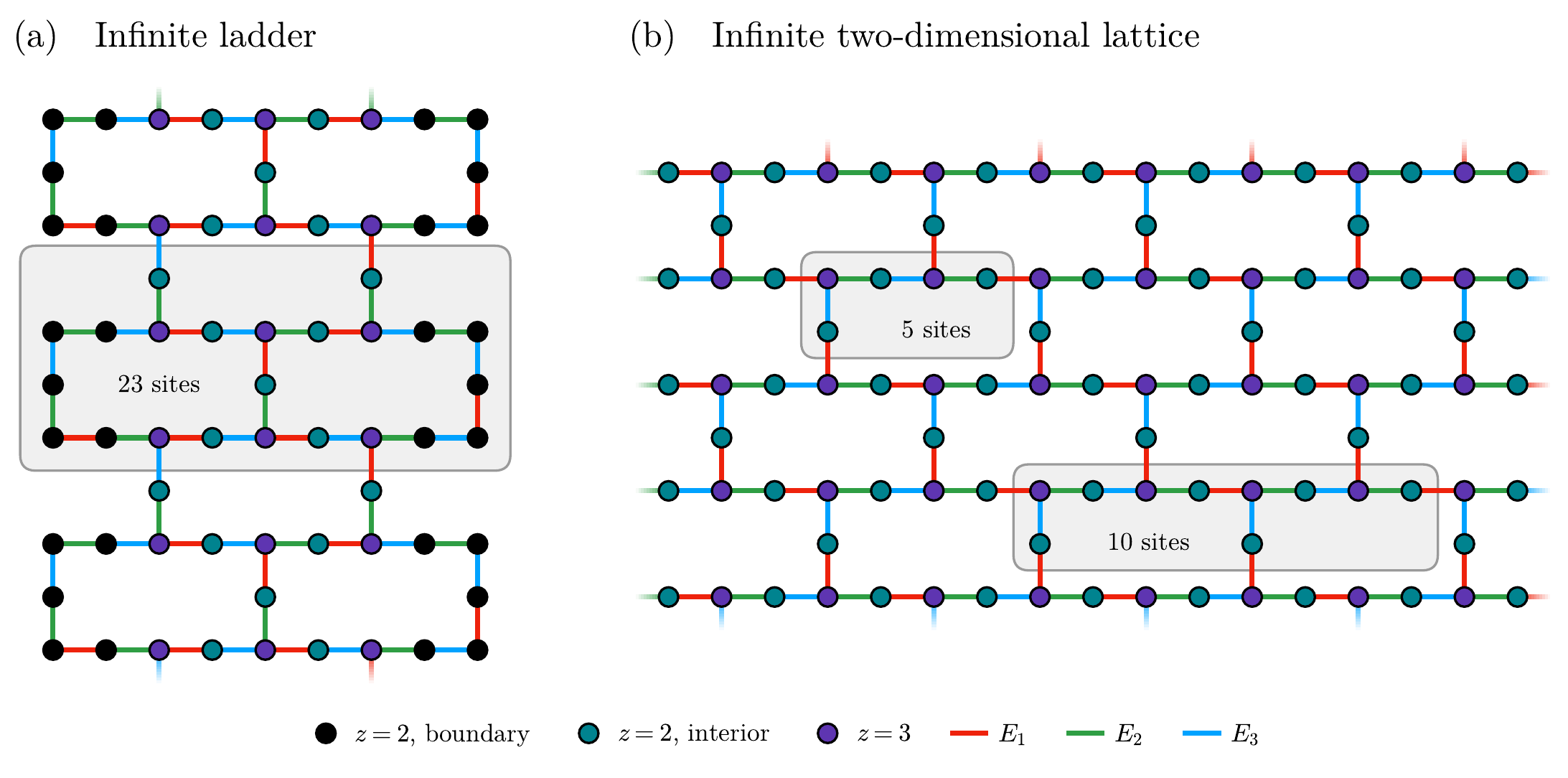}
\caption{\textbf{Unit cells of the infinite heavy-hex ladder and
the infinite two-dimensional lattice.} (a) The shaded 23-site unit
cell of the infinite ladder contains ten boundary spins and seven
interior spins with $z=2$, together with six junctions with $z=3$.
(b) The shaded regions show the five- and ten-site unit cells of the
infinite two-dimensional lattice in the brick-wall representation.
Translating either unit cell along both lattice directions generates
the full lattice without boundaries. As in Fig.~\ref{fig:geometries},
black and teal circles denote boundary and interior spins with two
neighbors, respectively, and purple circles denote junctions.
Red, green, and blue bonds correspond to $E_1$, $E_2$, and $E_3$,
respectively.}
\label{fig:infinite_geometries}
\end{figure*}

We represent this geometry using an infinite matrix-product state
(iMPS) with a 23-site unit cell (Fig.~\ref{fig:infinite_geometries}(a)).
The unit cell contains six three-coordinated junctions and seventeen
two-coordinated sites, of which ten lie on the boundary and seven
in the interior. The corresponding boundary fraction is therefore
\begin{equation}
f_{\mathrm b}^{\mathrm{ladder}} = \frac{10}{17} \simeq 0.588.
\label{eq:ladder_boundary_fraction}
\end{equation}
Boundary spins thus account for more than half of the two-coordinated
sites even in the limit of infinite ladder length. This geometry
allows us to investigate whether the magnetization oscillation
persists in the absence of ladder ends while retaining the transverse
boundaries of the experimental patches.

\subsection{Infinite two-dimensional heavy-hex lattice}
\label{app:infinite_lattice}

To investigate the two-dimensional thermodynamic limit, we extend
the heavy-hex lattice along both spatial directions and represent
the resulting translationally invariant system using infinite
graph-based projected entangled-pair states. In this
geometry, all two-coordinated sites belong to the bulk, and the
boundary fraction vanishes.

We consider two unit cells containing five and ten sites, as
illustrated in Fig.~\ref{fig:infinite_geometries}(b). The five-site unit cell
contains two three-coordinated sites belonging to the two sublattices
of the underlying honeycomb lattice and three two-coordinated sites
associated with its three bond directions. We obtain the ten-site
unit cell by doubling the five-site cell along one lattice direction.

For both unit cells, we exploit the translational invariance of the
tensor network to implement the Floquet evolution. We update the
tensors and bond weights associated with each inequivalent site and
bond within the unit cell, preserving the connectivity of the infinite
lattice across cell boundaries. Within the simple-update approximation,
the bond weights on neighboring edges represent the local environment
of each tensor. This allows us to evolve the state and evaluate
single-site observables directly in the thermodynamic limit.

Comparing the two unit cells provides an internal check on the
sensitivity of the simulated dynamics to the choice of unit cell.
Together with the infinite-ladder simulations, these calculations
allow us to distinguish the magnetization dynamics of an infinitely
extended system with a finite boundary fraction from that of the
two-dimensional bulk.

\section{Tensor-network simulation methods}
\label{app:methods}

\subsection{Graph-based projected entangled-pair states}
\label{sec:methods_peps}

We simulate the Floquet dynamics of the heavy-hex Ising magnet using
graph-based projected entangled-pair states
(gPEPS)~\cite{Verstraete2004,JahromiOrus2019}. In this representation,
the connectivity of the tensor network follows that of the underlying
lattice, allowing us to treat finite and infinite systems with different
coordination numbers within the same numerical framework.

We associate a tensor $A^{[i]}$ with each lattice site $i$, carrying
one physical index of dimension $d=2$ and $z_i$ virtual indices, where
$z_i$ is the coordination number of the site. Each virtual index
connects two neighboring tensors and has a maximum bond dimension $D$.
The heavy-hex lattice therefore gives rise to rank-three tensors on
two-coordinated sites and rank-four tensors on three-coordinated
junctions. We further associate a diagonal matrix of nonnegative bond
weights $\lambda^{[b]}$ with each virtual bond $b$ which both controls 
the amount of entanglement on each bond as well as represent a mean-field
 approximation to the local tensor environment. For the infinite
two-dimensional system, we impose translational invariance using the
five- and ten-site unit cells described in
Appendix~\ref{app:infinite_lattice}.

\paragraph{Floquet time evolution.}
We initialize the tensor network in the fully polarized product state
$\ket{\psi_0}=\ket{0}^{\otimes\Nq}$, which admits an exact
representation with bond dimension $D=1$. The time evolution proceeds
by applying the successive layers of the Floquet operator defined in
Eq.~\eqref{eq:UF}. Single-spin rotations about the $x$ and $z$ axes
act directly on the physical indices of the corresponding tensors and
can be applied exactly without increasing the bond dimension.

We apply the two-spin Ising gates using the simple-update
algorithm~\cite{Jiang2008,JahromiOrus2019}. For each bond $b$, we
absorb the surrounding bond weights into the two site tensors to
approximate their environment at the mean-field level. We contract
the tensors along $b$ with its weights $\lambda^{[b]}$, apply the
gate to the physical indices, and split the result by singular value
decomposition (SVD). We retain at most the $D$ largest singular
values as the new bond weights and reconstruct the site tensors from
the corresponding singular vectors by dividing out the surrounding
weights. Since the bonds in each set $E_k$ share no sites, we can
apply their gates independently within each layer.

At every truncation, we record the relative discarded weight
\begin{equation}
\varepsilon_{b,n}(D) =
\frac{\sum_{\alpha>D}\sigma_\alpha^2}
     {\sum_{\alpha}\sigma_\alpha^2},
\label{eq:discarded_weight}
\end{equation}
where $\sigma_\alpha$ are the singular values in decreasing order
obtained from the update of bond $b$ during Floquet cycle $n$.
The accumulated discarded weight provides the error measure used for
the magnetization extrapolation described in Appendix~\ref{app:w3}.

\paragraph{Evaluation of local observables.}
We evaluate single-site observables within the same mean-field
approximation used for the time evolution. We obtain the
lattice-averaged magnetizations $M$ and $\Mz$ from
Eqs.~\eqref{eq:M} and~\eqref{eq:Mz2}. Access to the individual site
magnetizations also allows us to resolve the contributions of
two-coordinated boundary and interior spins and three-coordinated
junctions to the observed oscillation.

Both the time evolution and the evaluation of local observables use
only the neighboring bond weights to represent the environment,
without requiring belief propagation or an explicit contraction of
the full tensor network. We assess the accuracy of the
resulting magnetizations through comparisons with exact time
evolution, independent TDVP simulations, and the experimental
measurements.

\paragraph{Numerical parameters.}
We perform gPEPS simulations over a range of bond dimensions starting
at $D=50$, with increments of 50 and finer increments of 25 near the
largest bond dimensions. For the finite lattices, we reach $D=1100$,
$1000$, and $875$ at 35, 51, and 74 qubits, respectively. For the
infinite two-dimensional lattice, we reach $D=1275$ and $1200$ using
the five- and ten-site unit cells, respectively. All gPEPS simulations
are performed using single-precision complex arithmetic
(\texttt{complex64}). Further details of the computational resources
and implementation are provided in Appendix~\ref{app:cost}.

\subsection{TDVP on finite lattices}
\label{sec:methods_tdvp}

The quasi-one-dimensional geometry of the finite heavy-hex lattices
discussed in Appendix~\ref{app:finite_geometries} makes matrix-product
states (MPS) particularly suitable for simulating their dynamics.
We represent the many-body state as an MPS with maximum bond
dimension $\chi$, following the site ordering shown in
\mbox{Fig.~\ref{fig:mps_mapping}(a)}, and perform the time evolution
using the time-dependent variational principle
(TDVP)~\cite{Haegeman2011,Haegeman2016,Paeckel2019}.

\paragraph{Hamiltonian representation of the Floquet circuit.}
To apply TDVP, we express each layer of the Floquet circuit in
Eq.~\eqref{eq:UF} as a unitary evolution generated by a time-independent
Hamiltonian $H_k$. The evolution over one Floquet cycle then takes
the form
\begin{equation}
\UF = e^{-iH_3} e^{-iH_2} e^{-iH_1},
\label{eq:UF_Hr}
\end{equation}
where each layer Hamiltonian is given by
\begin{equation}
H_k = \sum_{\langle i,j\rangle\in E_k} h_{ij}
      + \sum_{i\notin S(E_k)} h_i.
\label{eq:Hr}
\end{equation}
Here, $S(E_k)$ denotes the set of sites connected by the bonds in
$E_k$. The first term describes the evolution of interacting spin
pairs, while the second accounts for the single-spin rotations on
sites that do not participate in an Ising interaction during layer $k$.

The combined action of the single-spin rotations within each layer
is given by
\begin{equation}
Q = e^{-i\theta_z Z/2} e^{-i\theta_x X/2},
\label{eq:tdvp_single_gate}
\end{equation}
and the corresponding two-spin unitary acting on a bond
$\langle i,j\rangle\in E_k$ reads
\begin{equation}
G = e^{-i\theta_{zz}(Z\otimes Z)/2}(Q\otimes Q).
\label{eq:tdvp_pair_gate}
\end{equation}
We obtain the local Hamiltonians by evaluating the principal matrix
logarithms of the corresponding unitary operators,
\begin{equation}
h_i = i\operatorname{Log} Q,\qquad
h_{ij} = i\operatorname{Log} G.
\label{eq:tdvp_local_hamiltonians}
\end{equation}
Since the bonds within each set $E_k$ share no sites, all terms in
$H_k$ commute. This construction therefore provides an exact
Hamiltonian representation of the Floquet circuit without introducing
a Trotter approximation. We set the duration of each layer to unity
and integrate the resulting time evolution over $t\in[0,1]$.

\paragraph{Variational time evolution.}
Starting from the fully polarized product state, we initially employ
the two-site TDVP algorithm, which allows the MPS bond dimension to
grow adaptively as entanglement develops during the evolution. Once
the bond dimension reaches the prescribed maximum $\chi$, we switch
to the one-site TDVP algorithm and continue the evolution at fixed
bond dimension.

Within one-site TDVP, the Schrödinger equation is projected onto the
tangent space of the MPS manifold,
\begin{equation}
\frac{\partial}{\partial t}\ket{\phi_k(t)}
= -iP_T[\phi_k(t)]H_k\ket{\phi_k(t)},
\label{eq:tdvp_projected}
\end{equation}
where $\ket{\phi_k(t)}$ denotes the MPS approximation to the evolving
state during layer $k$, and $P_T[\phi_k(t)]$ is the orthogonal
projector onto its tangent space. For a time-independent Hamiltonian,
the projected evolution conserves both the norm of the state and the
expectation value of the Hamiltonian within each layer.

As entanglement grows, the fixed bond dimension increasingly restricts
the dynamics accessible to the MPS. The component of the Hamiltonian
evolution outside the tangent space provides a natural measure of the
resulting projection error. We use this quantity to extrapolate the
magnetization beyond the regime of direct bond-dimension convergence,
as described in Appendix~\ref{app:tdvp_residual}.

\paragraph{Numerical parameters and time-step extrapolation.}
For the 51-qubit lattice, we perform simulations at bond dimensions
$\chi\in\{1024,2048,3072,4096\}$. For each bond dimension, we integrate
the evolution using five different time steps,
$\Delta t\in\{1,0.5,0.2,0.1,0.05\}$. Each Floquet cycle therefore
requires $3/\Delta t$ TDVP time steps.

To reduce the numerical integration error, we extrapolate the
magnetization to the limit $\Delta t\to 0$ independently at each
bond dimension and Floquet cycle. For either observable
$O\in\{M,\Mz\}$, we use the expansion
\begin{equation}
O(\Delta t) = O_0 + a_2\Delta t^2 + a_4\Delta t^4,
\label{eq:tdvp_timestep}
\end{equation}
where $O_0$ is the extrapolated value and $a_2$ and $a_4$ are fitting
parameters. The resulting magnetization curves are shown in
Fig.~\ref{fig:conv51tdvp}.

For the 35-qubit benchmark, we use smaller bond dimensions,
$\chi\in\{64,128,256,512\}$, to reproduce the regime of limited
entanglement capacity encountered in the larger systems. This allows
us to assess the accuracy of the residual extrapolation against exact
time evolution over all 40 Floquet cycles.

\subsection{iTDVP on the infinite ladder}
\label{sec:methods_itdvp}

To simulate the Floquet dynamics of the infinitely long heavy-hex
ladder, we employ the infinite-system time-dependent variational
principle (iTDVP). We represent the quantum state as an infinite
matrix-product state (iMPS) with a translationally invariant unit
cell of $\ell=23$ sites, as described in
Appendix~\ref{app:infinite_ladder}. The Hamiltonians $H_k$ associated
with the three layers of the Floquet evolution are represented as
matrix-product operators (MPOs) with the same periodicity as the
underlying lattice.

\paragraph{Infinite matrix-product-state representation.}
We express the iMPS in the mixed canonical form, with left- and
right-canonical tensors $A_L^s(i)$ and $A_R^s(i)$, respectively, and
center tensors $A_C^s(i)$ satisfying
\begin{equation}
A_C^s(i) = A_L^s(i) C_i = C_{i-1} A_R^s(i),
\label{eq:itdvp_mixed}
\end{equation}
where $s$ denotes the physical index, $i=1,\ldots,\ell$ labels the
sites within the unit cell, and $C_i$ is the $\chi\times\chi$ matrix
associated with the virtual bond connecting sites $i$ and $i+1$.
The canonical tensors satisfy the orthonormality conditions
\begin{equation}
\begin{aligned}
\sum_s A_L^{s\dagger}(i)A_L^s(i) &= \mathbb{I},\\
\sum_s A_R^s(i)A_R^{s\dagger}(i) &= \mathbb{I}.
\end{aligned}
\label{eq:itdvp_canonical}
\end{equation}
The site and bond indices are continued periodically across the unit
cell, with $C_0=C_\ell$ connecting neighboring unit cells. The
singular values of $C_i$ correspond to the Schmidt coefficients
associated with a bipartition of the infinite system across bond $i$.

\paragraph{Variational time evolution.}
We extend the projector-splitting formulation of
TDVP~\cite{Haegeman2016} to an infinite MPS with a repeating unit
cell. At each site, the contraction of the Hamiltonian MPO with the
left and right environments of the infinite tensor network defines
an effective single-site Hamiltonian $\mathcal{H}_i$ and an effective
bond Hamiltonian $\mathcal{K}_i$.

For a time step $\Delta t$, we perform two successive sweeps through
the unit cell in opposite directions, each of duration
$\delta=\Delta t/2$. During a right-moving sweep, the center tensor
evolves forward in time according to
\begin{equation}
\widetilde{A}_C(i) = e^{-i\delta\mathcal{H}_i}A_C(i).
\label{eq:itdvp_site}
\end{equation}
A QR decomposition of the evolved tensor yields the updated
left-canonical tensor and bond matrix,
\begin{equation}
\widetilde{A}_C^s(i) = \widetilde{A}_L^s(i)\widetilde{C}_i.
\label{eq:itdvp_qr}
\end{equation}
We subsequently update the left environment and evolve the bond
matrix backward in time,
\begin{equation}
C_i' = e^{+i\delta\mathcal{K}_i}\widetilde{C}_i.
\label{eq:itdvp_bond}
\end{equation}
The center tensor at the next site is then constructed as
\begin{equation}
A_C^s(i+1) = C_i'A_R^s(i+1).
\label{eq:itdvp_next}
\end{equation}
The left-moving sweep follows the analogous procedure with the roles
of the left- and right-canonical tensors interchanged and an LQ
decomposition replacing the QR decomposition. The local
time-evolution operators are applied using a Lanczos algorithm.

\paragraph{Self-consistent evolution of the infinite unit cell.}
In an infinite system, the bond connecting successive unit cells
must remain consistent with the translational invariance of the
evolving state. Following a procedure similar to that implemented in
the Matrix Product Toolkit~\cite{OsborneMpITDVP}, we determine the
bond matrix connecting neighboring unit cells self-consistently
during each directional sweep.

Starting from the bond matrix of the initial state at the beginning
of a directional update, we repeat the sweep through the unit cell,
updating the boundary environments and the corresponding bond
matrix at each iteration. During a right-moving sweep, the input
right-canonical tensors remain fixed, while the left-canonical
tensors and their associated environments are updated successively.
Each iteration restarts from the same input tensors, and the bond matrix
carried over from the previous iteration is first evolved backward by
$\delta$, like every other bond, so that iterations do not accumulate time.
The opposite convention applies to a left-moving sweep.

Denoting the bond matrix obtained after iteration $j$ by $S^{(j)}$,
we monitor convergence through the normalized distance
\begin{equation}
r_j = \min_{\phi}
\left\|
\frac{S^{(j)}}{\|S^{(j)}\|_F} -
e^{i\phi}\frac{S^{(j-1)}}{\|S^{(j-1)}\|_F}
\right\|_F,
\label{eq:itdvp_boundary}
\end{equation}
where $\|\cdot\|_F$ denotes the Frobenius norm. The minimization
over $\phi$ removes the arbitrary relative phase between successive
bond matrices. The directional update converges when $r_j$ falls
below a prescribed tolerance $\epsilon_{\text{seam}}$.

These iterations determine a single self-consistent evolution of
duration $\delta$, and physical time advances only once upon
completion of the directional update. The combination of left- and
right-moving sweeps provides a symmetric integration scheme with
an expected second-order accuracy in $\Delta t$, provided that the
local evolution and the self-consistency equations are solved to
sufficient precision.

\paragraph{Gauge restoration and numerical parameters.}
After each directional update, we restore the mixed canonical
representation through successive QR and LQ decompositions. After each full time step, we monitor deviations from the canonical form using
\begin{equation}
\begin{aligned}
\varepsilon_L^2 &=
\sum_{i,s}\left\|A_C^s(i)-A_L^s(i)C_i\right\|_F^2,\\
\varepsilon_R^2 &=
\sum_{i,s}\left\|A_C^s(i)-C_{i-1}A_R^s(i)\right\|_F^2.
\end{aligned}
\label{eq:itdvp_gauge}
\end{equation}
Whenever either deviation exceeds the prescribed tolerance, we
restore the canonical form using the positive fixed point of the
unit-cell transfer operator and reconstruct the canonical tensors
through polar decomposition at fixed bond dimension. We perform
the infinite-system simulations using double-precision arithmetic
to maintain numerical stability during the self-consistent evolution.

For the infinite heavy-hex ladder, we perform simulations at bond
dimensions $\chi=512$, $1024$, $2048$ and $4096$ at $\Delta t=0.1$ and $\epsilon_{\text{seam}}=10^{-3}$. We evaluate the
longitudinal magnetization of each inequivalent site within the
unit cell and obtain $M$ and $\Mz$ by averaging over the
corresponding sets of sites. Unlike for the finite systems, we use the
accumulated projection residual over each timestep $\Delta t$ to extrapolate the magnetization to vanishing projection error.

\subsection{Comparison with PEPS-BP}
\label{sec:methods_peps_bp}

The accuracy and computational cost of PEPS simulations depend on
the approximation used to represent the environment of the tensors
during time evolution and the evaluation of observables. In our
gPEPS simulations, the environment is approximated by the diagonal
bond weights associated with neighboring tensors, as described in
Appendix~\ref{sec:methods_peps}. An alternative approach employs
belief propagation (BP) to construct approximate local environments
through iterative message passing between neighboring
tensors~\cite{TindallBPPRX2024}.

In the PEPS-BP simulations of Leviatan \emph{et al.}~\cite{QedmaFloquet2026},
belief propagation is applied to the double-layer tensor network
representing the norm of the quantum state. The resulting messages
are used to construct local environments for the evaluation of
observables and to determine the bond weights used in truncation.
Although belief propagation provides an exact contraction for tree
tensor networks, the presence of closed loops in the heavy-hex lattice
introduces an additional approximation~\cite{pepsbp,TindallBP2023}.

To assess the accuracy of the two approaches at comparable bond
dimensions, we compare our gPEPS simulations with the published
PEPS-BP results at $D=512$ and $D=700$ for the 51-qubit lattice.
We extract the PEPS-BP magnetization curves from Fig.~3(a) of
Leviatan \emph{et al.}~\cite{QedmaFloquet2026} and evaluate their
deviations from two independent references, the residual-extrapolated TDVP
magnetization and the error-mitigated quantum hardware measurements.

We consider Floquet cycles $n=11$--$17$, covering the regime in which
the published PEPS-BP simulations begin to lose convergence. For each
bond dimension and reference, we compute the maximum absolute
deviation and the root-mean-square (RMS) deviation,
\begin{align}
\Delta_{\mathrm{max}} &=
\max_{11\leq n\leq17}
\left|M_D(n)-M_{\mathrm{ref}}(n)\right|,
\label{eq:peps_bp_max}\\
\Delta_{\mathrm{RMS}} &=
\sqrt{\frac{1}{7}\sum_{n=11}^{17}
\left[M_D(n)-M_{\mathrm{ref}}(n)\right]^2},
\label{eq:peps_bp_rms}
\end{align}
where $M_D(n)$ denotes the raw magnetization at bond dimension $D$.

\begin{table}[!htb]
\centering
\footnotesize
\setlength{\tabcolsep}{3pt}
\begin{tabular*}{\columnwidth}{@{\extracolsep{\fill}}llcccc@{}}
\toprule
 & & \multicolumn{2}{c}{TDVP} &
 \multicolumn{2}{c}{QESEM-Extrapolated} \\
\cmidrule(lr){3-4}\cmidrule(lr){5-6}
$D$ & Method & Max & RMS & Max & RMS \\
\midrule
512 & gPEPS   & 33 & 15 & 41 & 20 \\
512 & PEPS-BP & 70 & 37 & 78 & 42 \\
\midrule
700 & gPEPS   & 21 &  9 & 28 & 13 \\
700 & PEPS-BP & 56 & 27 & 63 & 32 \\
\bottomrule
\end{tabular*}
\caption{\textbf{Accuracy of gPEPS and PEPS-BP at matched bond
dimensions.} For the 51-qubit lattice, we report the maximum absolute
(Max) and root-mean-square (RMS) deviations of the mean magnetization
$M$ over Floquet cycles 11--17 in units of $10^{-3}$. The two pairs
of columns use residual-extrapolated TDVP and the error-mitigated
experimental measurements (QESEM-Extrapolated) as references,
respectively. The PEPS-BP results and experimental data are from
Leviatan \emph{et al.}~\cite{QedmaFloquet2026}.}
\label{tab:bp}
\end{table}

As shown in Table~\ref{tab:bp}, gPEPS yields smaller deviations
from both references at the two bond dimensions considered. At
$D=512$, the RMS deviation from the residual-extrapolated TDVP magnetization
decreases from $3.7\times10^{-2}$ for PEPS-BP to $1.5\times10^{-2}$
for gPEPS. At $D=700$, the corresponding deviations are
$2.7\times10^{-2}$ and $0.9\times10^{-2}$, respectively. A similar
improvement is observed when comparing both methods with the
error-mitigated hardware measurements.

The dependence of the magnetization on bond dimension is also
weaker for gPEPS over the same interval. The RMS difference between
the $D=512$ and $D=700$ magnetization curves is $7\times10^{-3}$
for gPEPS and $1.0\times10^{-2}$ for PEPS-BP.

These results indicate that, for the Floquet dynamics and observables
considered here, the mean-field environment employed in the
simple-update algorithm is sufficient to achieve closer agreement
with both independent references at the bond dimensions tested.
A separate comparison of their computational requirements is
provided in Appendix~\ref{app:cost}.

\section{Error extrapolation and drift correction}
\label{app:extrapolation}

\subsection{gPEPS W3 extrapolation}
\label{app:w3}

During the gPEPS time evolution, the application of each two-spin
gate increases the virtual bond dimension, which is subsequently
truncated to a maximum value $D$. The relative discarded weight
$\varepsilon_{b,n}(D)$, defined in Eq.~\eqref{eq:discarded_weight},
provides a local measure of the truncation error associated with the
update of bond $b$ during Floquet cycle $n$. Summing these contributions
over all updated bonds and all cycles through $n$, we define the
accumulated truncation error as
\begin{equation}
\Wtr_D(n) = \sum_{k=1}^{n}\sum_b \varepsilon_{b,k}(D).
\label{eq:W}
\end{equation}
For each bond dimension $D$, $\Wtr_D(n)$ is a nondecreasing function
of the number of Floquet cycles and provides a measure of the
cumulative truncation incurred during the time evolution.

\paragraph{Extrapolation in the accumulated truncation error.}
Following the error-based extrapolation approaches of
Refs.~\cite{Corboz2016,Hubig2018} and the nonzero-noise extrapolation
of Ref.~\cite{NonZeroNoise2025}, we use $\Wtr_D(n)$ as the
extrapolation variable. At each Floquet cycle $n$, we fit the
magnetization obtained at different bond dimensions to the
three-parameter ansatz
\begin{equation}
M(D,n) = \Minf(n) + b(n)\,\Wtr_D(n) + c(n)\,\Wtr_D(n)^{3/2},
\label{eq:w3}
\end{equation}
where $\Minf(n)$ denotes the extrapolated magnetization in the
limit of vanishing accumulated truncation error, and $b(n)$ and
$c(n)$ are cycle-dependent fitting coefficients. We refer to this
scheme as W3, where $\Wtr$ denotes the accumulated discarded weight
and the index 3 indicates the number of fitting parameters.

The exponent $3/2$ is determined by comparison with the exact
dynamics of the 35-qubit lattice and is subsequently kept fixed for
all other system sizes. Allowing the exponent to vary introduces an
additional fitting parameter without improving the agreement with
the exact dynamics. We perform the extrapolation using bond
dimensions $D\geq300$, independently for the mean magnetization $M$
and the magnetization $\Mz$ of two-coordinated sites.

\paragraph{Stability of the extrapolation.}
To assess the sensitivity of the extrapolated magnetization to the
range of bond dimensions included in the fit, we repeat the
extrapolation in Eq.~\eqref{eq:w3} while progressively increasing
the minimum bond dimension. Starting from $D_{\min}=300$, we
successively consider $D_{\min}=350,400,\ldots$, retaining at
least five bond dimensions in each fit.

We define the \emph{sweep spread} as the difference between the
maximum and minimum values of $\Minf(n)$ obtained from these fits.
A small spread indicates that the extrapolated magnetization is
insensitive to the inclusion of simulations at smaller bond
dimensions. An increasing spread signals that the available data
no longer sufficiently constrain the extrapolation to $\Wtr_D(n)=0$.

This diagnostic provides an internal consistency check that can be
applied independently of exact or experimental reference data.
We further use it to select the time window over which the
extrapolated magnetization determines the plateau level in the
drift-correction procedure described in Appendix~\ref{app:drift}.

\paragraph{Limitations at late Floquet cycles.}
On the 51-qubit lattice, extrapolation in the accumulated truncation
error extends the reliable estimate of the magnetization from cycle
15 to cycle 21. By cycle 21, however, the accumulated truncation
error $\Wtr_D(21)$ exceeds $1.6$ for all bond dimensions considered,
including $D=1000$, while the variation in $\Wtr_D$ across the
available bond dimensions is less than $0.5$. Consequently, the
extrapolation to vanishing truncation error extends over a distance
several times larger than the range covered by the simulation data.

In this regime, the extrapolated magnetization becomes increasingly
sensitive to the functional form of the fitting ansatz. We
investigate several alternative extrapolation schemes, including
polynomial fits up to third order, power-law fits with a variable
exponent, Pad\'e approximants, and saturating and
Gaussian--exponential functions. We also consider global fits that
constrain the functional dependence on $\Wtr_D$ across different
Floquet cycles. None of these approaches substantially extends the
range of reliable extrapolation.

Despite this limitation, the finite-bond-dimension magnetization
retains the oscillatory component of the dynamics at later cycles.
The truncation-induced drift varies smoothly with the accumulated
truncation error, whereas the physical oscillation occurs on a
timescale of four to five Floquet cycles. This separation of
timescales forms the basis of the drift-correction procedure
introduced in Appendix~\ref{app:drift}.

\subsection{gPEPS drift correction}
\label{app:drift}

At late Floquet cycles, the finite bond dimension introduces a
systematic drift in the gPEPS magnetization that limits the accuracy
of the extrapolation described in Appendix~\ref{app:w3}. Despite
this drift, the oscillatory component of the magnetization remains
well resolved and exhibits only a weak dependence on the bond
dimension. This observation allows us to exploit the separation of
timescales between the slowly varying truncation-induced drift and
the physical oscillation, whose period is approximately $4.8$
Floquet cycles.

Our approach follows the principle of trend--cycle decomposition,
commonly employed in time-series analysis and the removal of
systematic instrumental drift~\cite{Whittaker1923,HodrickPrescott1997,Stumpe2012}.
We exploit the smooth dependence of the truncation-induced drift on
the accumulated truncation error $\Wtr_D(n)$ to separate it from the
oscillatory component of the magnetization. We then combine the
extracted oscillation with the plateau level obtained from the
extrapolation to vanishing truncation error. We perform this
procedure independently for $M$ and $\Mz$.

\paragraph{Estimation of the plateau level.}
We determine the plateau level $L(n)$ from the extrapolated
magnetization $\Minf(n)$ over an early time window $[11,n_a]$,
where the extrapolation remains stable. We select the upper bound
$n_a$ using the sweep-spread diagnostic introduced in
Appendix~\ref{app:w3}. Specifically, $n_a$ is the last Floquet
cycle for which the sweep spread remains below $2\times10^{-2}$
continuously from cycle 11.

For a window containing at least nine Floquet cycles, we fit
$\Minf(n)$ to a linear function of $n$, allowing for the slow
decay of the prethermal plateau. For shorter windows, we
approximate the plateau by a constant, the mean of
the last seven extrapolated magnetizations in the window, or of
all of them when the window contains fewer than seven.
Table~\ref{tab:windows}
summarizes the selected windows and the corresponding plateau
models for the finite and infinite heavy-hex lattices.

\begin{table}[t]
\centering
\footnotesize
\setlength{\tabcolsep}{3.5pt}
\begin{tabular}{lcccc}
\toprule
 & \multicolumn{2}{c}{$M$} & \multicolumn{2}{c}{$\Mz$}\\
\cmidrule(lr){2-3}\cmidrule(lr){4-5}
Lattice & Window & Model & Window & Model\\
\midrule
35 qubits & 11--15 & Constant & 11--16 & Constant\\
51 qubits & 11--17 & Constant & 11--19 & Linear\\
74 qubits & 11--17 & Constant & 11--19 & Linear\\
$\infty$, 5-site unit cell & 11--14 & Constant & 11--15 & Constant\\
$\infty$, 10-site unit cell & 11--15 & Constant & 11--15 & Constant\\
\bottomrule
\end{tabular}
\caption{\textbf{Fitting windows and models for the prethermal
plateau.} The columns give the range of Floquet cycles and the
model (constant or linear) used for $M$ and $\Mz$. We select each
window independently using the spread of the extrapolated values
described in Appendix~\ref{app:w3}.}
\label{tab:windows}
\end{table}

\paragraph{Extraction of the oscillatory component.}
To extract the oscillatory component, we consider the magnetization
$M_{D_{\max}}(n)$ obtained at the largest available bond dimension.
Over the interval $n_a<n\leq40$, we fit the magnetization to a
quadratic function of the accumulated truncation error
$\Wtr_{D_{\max}}(n)$. Subtracting this smooth contribution from
the simulated magnetization yields the residual
\begin{equation}
r(n) = M_{D_{\max}}(n) - \mathrm{trend}\bigl(\Wtr_{D_{\max}}(n)\bigr),
\label{eq:resid}
\end{equation}
where $\mathrm{trend}(\Wtr)$ denotes the fitted quadratic function.
By construction, the residual has a vanishing mean over the fitting
interval and retains the oscillatory component of the magnetization.

\paragraph{Drift-corrected magnetization.}
We reconstruct the magnetization at late Floquet cycles by combining
the plateau level $L(n)$ with the oscillatory component $r(n)$. The
resulting drift-corrected estimate is given by
\begin{equation}
M_{\mathrm{dc}}(n) =
\begin{cases}
\Minf(n), & n\leq n_a,\\[4pt]
L(n)+r(n), & n>n_a.
\end{cases}
\label{eq:drift_corrected}
\end{equation}
The drift-correction procedure requires only the magnetization and
accumulated truncation errors obtained from the gPEPS simulations.
Once the extrapolation scheme has been established, the correction
can be applied independently of exact, TDVP, or experimental
reference data. This allows us to employ the same procedure for the
infinite two-dimensional heavy-hex lattice in the thermodynamic limit.

\paragraph{Dependence on the bond dimension.}
The drift-correction procedure relies on the assumption that the
oscillatory component of the magnetization is only weakly affected
by truncation. We test this assumption by independently extracting
the residual $r(n)$ at different bond dimensions. On the 51-qubit
lattice, the residuals obtained at $D=500$, $700$, and $1000$ agree
to within $1$--$2\times10^{-3}$, despite differences of up to $0.1$
in the raw magnetization and $30$--$50\%$ in the accumulated
truncation error. This agreement supports the separation of the
truncation-induced drift from the physical oscillation and provides
an internal consistency check of the drift-correction procedure.

\paragraph{Residual systematic error.}
The dominant remaining source of systematic error arises from the
estimation of the prethermal plateau. The exact dynamics of the
35-qubit lattice and the residual-extrapolated TDVP simulations at
51 qubits indicate a slow decay of the plateau of approximately
$10^{-3}$ per Floquet cycle. A constant plateau level determined
from the early time window neglects this decay and consequently
leads to an increasing overestimation of the magnetization at
later cycles. For a linear plateau model, the accuracy of the
extrapolation is similarly limited by the short interval available
to determine its slope.

The resulting systematic deviation is expected to grow approximately
as $(n-n_a)\times10^{-3}$ when the plateau decay is neglected.
This behavior is consistent with the increasing root-mean-square
deviation observed in Table~\ref{tab:rms}. For the 35-qubit lattice,
the deviation of the drift-corrected mean magnetization from the
exact dynamics increases from $2.4\times10^{-3}$ over cycles 22--25
to $1.73\times10^{-2}$ over cycles 36--40. An independent
determination of the prethermal plateau decay could further improve
the accuracy of the drift-corrected magnetization at late Floquet
cycles.

\subsection[Projection residual and TDVP extrapolation]%
{Projection residual and\\TDVP extrapolation}
\label{app:tdvp_residual}

Restricting the time evolution to a matrix-product-state manifold
of fixed bond dimension introduces a projection error that can grow
as the evolving state develops entanglement beyond the variational
capacity of the MPS. Within the TDVP framework, this error can be
quantified through the component of the Hamiltonian evolution that
lies outside the tangent space of the variational manifold.

\begin{figure*}[!t]
\centering
\includegraphics[width=\textwidth]{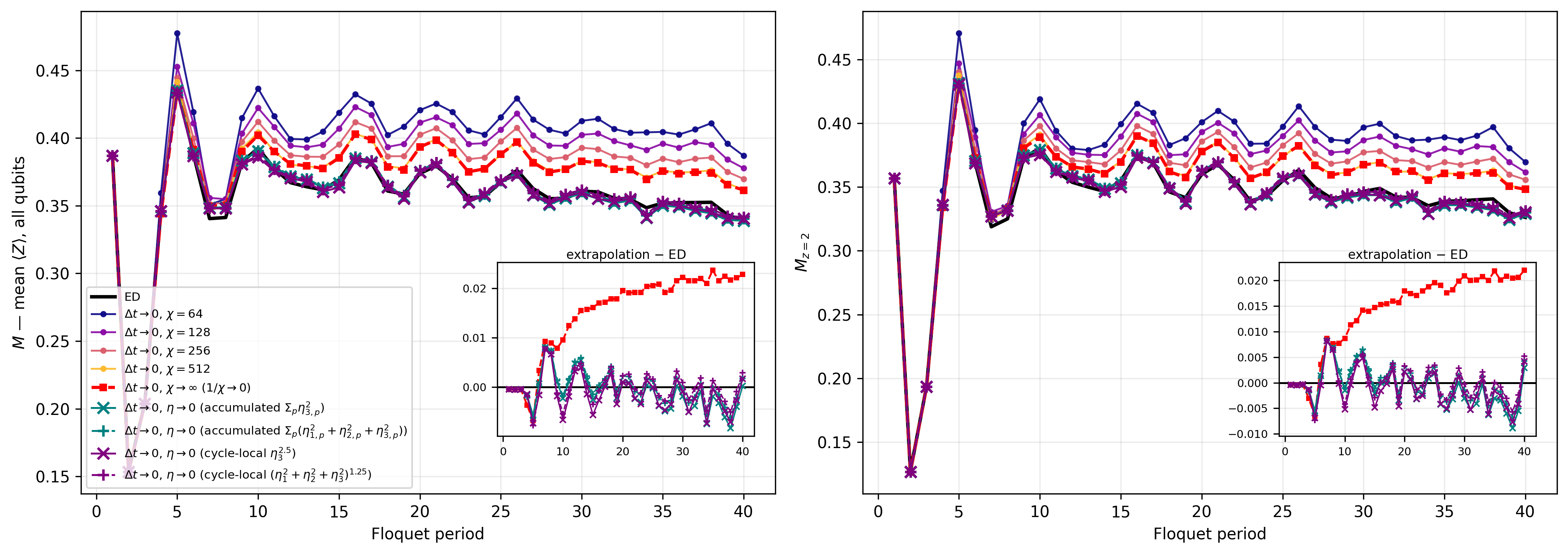}
\caption{\textbf{Calibration of the TDVP residual extrapolation
against exact dynamics at 35 qubits.} The panels show the mean
magnetization $M$ (left) and the magnetization $\Mz$ of spins with two
neighbors (right) over 40 Floquet cycles. Solid curves
show exact evolution (black) and TDVP results at $\chi=64$, $128$,
$256$, and $512$, extrapolated to $\Delta t\to0$. Red dashed curves
show the linear extrapolation in $1/\chi$. Teal and purple markers
denote extrapolations using the accumulated and single-cycle
projection residuals, respectively. Crosses use the residual at the
end of each cycle, while plus signs include contributions from all
three layers. The insets show the difference between each extrapolated
magnetization and the exact result.}
\label{fig:TDVP_L35_fit}
\end{figure*}

\paragraph{Projection residual.}
Consider the evolution within a Floquet layer $k$, generated by the
time-independent Hamiltonian $H_k$ defined in
Appendix~\ref{sec:methods_tdvp}. The exact quantum state satisfies
the Schrödinger equation
\begin{equation}
\frac{\partial}{\partial t}\ket{\psi_k(t)}
= -iH_k\ket{\psi_k(t)},
\end{equation}
where $t\in[0,1]$ denotes the time within the layer. The corresponding
one-site TDVP evolution is governed by Eq.~\eqref{eq:tdvp_projected}.
We define the projection-residual vector as
\begin{equation}
\ket{R_k(t)} =
\bigl(\mathbb{I}-P_T[\phi_k(t)]\bigr)H_k\ket{\phi_k(t)},
\label{eq:tdvp_residual_vector}
\end{equation}
where $P_T[\phi_k(t)]$ is the orthogonal projector onto the tangent
space of the MPS at time $t$. The norm of this vector,
\begin{equation}
\eta_k(t)=\bigl\|\ket{R_k(t)}\bigr\|,
\end{equation}
quantifies the instantaneous projection error. Using the orthogonality
of the tangent-space projector, the squared residual can be evaluated
as
\begin{equation}
\eta_k^2(t) = \langle H_k^2\rangle_t
- \bigl\|P_T[\phi_k(t)]H_k\ket{\phi_k(t)}\bigr\|^2,
\label{eq:tdvp_residual_squared}
\end{equation}
where the expectation value is taken in $\ket{\phi_k(t)}$.

To establish the connection between the projection residual and the
accumulated error in the quantum state, we introduce the difference
between the exact and variational states,
\begin{equation}
\ket{e_k(t)}=\ket{\psi_k(t)}-\ket{\phi_k(t)}.
\end{equation}
Subtracting the corresponding equations of motion gives
\begin{equation}
\frac{\partial}{\partial t}\ket{e_k(t)}
= -iH_k\ket{e_k(t)}-i\ket{R_k(t)}.
\end{equation}
Integrating this equation yields
\begin{equation}
\begin{aligned}
\ket{e_k(t)} ={}& e^{-iH_kt}\ket{e_k(0)}\\
&-i\int_0^t e^{-iH_k(t-s)}\ket{R_k(s)}\,ds.
\end{aligned}
\end{equation}
Since the evolution generated by $H_k$ is unitary, applying the
triangle inequality gives
\begin{equation}
\|e_k(t)\|\leq\|e_k(0)\|+\int_0^t\eta_k(s)\,ds.
\label{eq:res_integral}
\end{equation}
Applying this bound successively to the three layers of a Floquet
cycle, we obtain
\begin{equation}
\|e_3(1)\|\leq\|e_1(0)\|+
\sum_{k=1}^{3}\int_0^1\eta_k(s)\,ds.
\label{eq:residual_integral}
\end{equation}
The time-integrated projection residual thus provides an upper bound
on the growth of the state error during one-site TDVP evolution in
the continuous-time limit.

\paragraph{Extrapolation in the accumulated projection residual.}
Evaluating the projection residual requires the contraction of the
squared Hamiltonian, which introduces a considerable computational
overhead when performed at every time step. We therefore investigate
whether sampling the residual at discrete points during the Floquet
evolution provides a suitable error measure for extrapolating local
observables.

We denote by $\eta_{k,n}(\chi)$ the projection residual evaluated
at the end of layer $k$ of Floquet cycle $n$, for an MPS with bond
dimension $\chi$. We define the accumulated squared projection
residual per site as
\begin{equation}
\mathcal{R}_{\chi}(n)=
\frac{1}{\Nq}\sum_{p=1}^{n}\eta_{3,p}^2(\chi),
\label{eq:tdvp_accumulated}
\end{equation}
where the sum includes the residual evaluated at the end of each
complete Floquet cycle.

For each cycle $n$, we extrapolate the magnetization across different
bond dimensions using the linear ansatz
\begin{equation}
O_{\chi}(n)=O_{\mathrm{ext}}(n)+a(n)\mathcal{R}_{\chi}(n),
\label{eq:tdvp_residual_fit}
\end{equation}
where $O\in\{M,\Mz\}$, $a(n)$ is a fitting parameter, and
$O_{\mathrm{ext}}(n)$ is the extrapolated observable in the limit
of vanishing accumulated projection residual.

The use of the accumulated squared residual as an extrapolation
variable is motivated by the accumulation of projection errors
during the time evolution. The relationship between this quantity
and the error in the magnetization is determined empirically through
comparisons with exact simulations.

\subsubsection{Calibration against exact dynamics}
\label{sec:app_residual}

We assess the residual extrapolation using the 35-qubit heavy-hex
lattice, for which exact time evolution is available over all 40
Floquet cycles. We restrict the MPS bond dimensions to
$\chi\in\{64,128,256,512\}$ to reproduce the regime of limited
entanglement capacity encountered in the larger systems.

We compare four different choices of the extrapolation variable.
In addition to the accumulated squared residual evaluated at the
end of each Floquet cycle, we consider the accumulated residual
over all three layers,
\begin{equation}
\mathcal{R}_{\chi}^{\mathrm{layers}}(n)=
\frac{1}{\Nq}\sum_{p=1}^{n}\sum_{k=1}^{3}\eta_{k,p}^2(\chi).
\label{eq:tdvp_accumulated_layers}
\end{equation}
We further investigate whether the residual evaluated within a single
Floquet cycle can provide a comparable estimate of the magnetization
error. For this purpose, we introduce two additional extrapolation
variables,
\begin{align}
\mathcal{R}_{\chi}^{\mathrm{local}}(n)
&=\left[\frac{\eta_{3,n}^2(\chi)}{\Nq}\right]^{\alpha/2},
\label{eq:tdvp_local}\\
\mathcal{R}_{\chi}^{\mathrm{local,layers}}(n)
&=\left[\frac{1}{\Nq}\sum_{k=1}^{3}\eta_{k,n}^2(\chi)\right]^{\alpha/2},
\label{eq:tdvp_local_layers}
\end{align}
where the exponent $\alpha$ is determined by comparison with the
exact magnetization.

Figure~\ref{fig:TDVP_L35_fit} compares the four residual extrapolation
schemes with a conventional linear extrapolation in $1/\chi$. Both
accumulated residuals yield nearly identical magnetization dynamics,
indicating that sampling the residual at the end of each Floquet
cycle is sufficient for the present problem. For the two
extrapolations based on the residual within a single cycle, we find
that $\alpha=2.5$ provides the closest agreement with the exact
dynamics.

All four residual extrapolations substantially reduce the systematic
upward bias observed in the conventional bond-dimension extrapolation.
We therefore adopt the accumulated squared residual evaluated at the
end of each Floquet cycle as our primary extrapolation variable and
use the single-cycle residual with $\alpha=2.5$ as an independent
consistency check. We apply both procedures to the larger lattices
without further adjustment of the extrapolation parameters.

\subsection{Convergence criteria}
\label{sec:methods_convergence}

We assess the accuracy of the tensor-network simulations through
convergence with respect to the numerical control parameters,
comparisons between independent tensor-network methods, and
validation against exact dynamics and experimental measurements.
These complementary checks are particularly important at late
Floquet cycles, where the experimental data are no longer available
and the increasing entanglement limits the accuracy of
finite-bond-dimension simulations.

We perform the convergence analysis independently for the mean
magnetization $M$ and the magnetization $\Mz$ of two-coordinated
sites. For each observable, we determine the range of Floquet cycles
over which the corresponding convergence criteria are satisfied
continuously. The common range of convergence is determined by the
more restrictive of the two observables.

\begin{figure}[!b]
\centering
\includegraphics[width=\columnwidth]{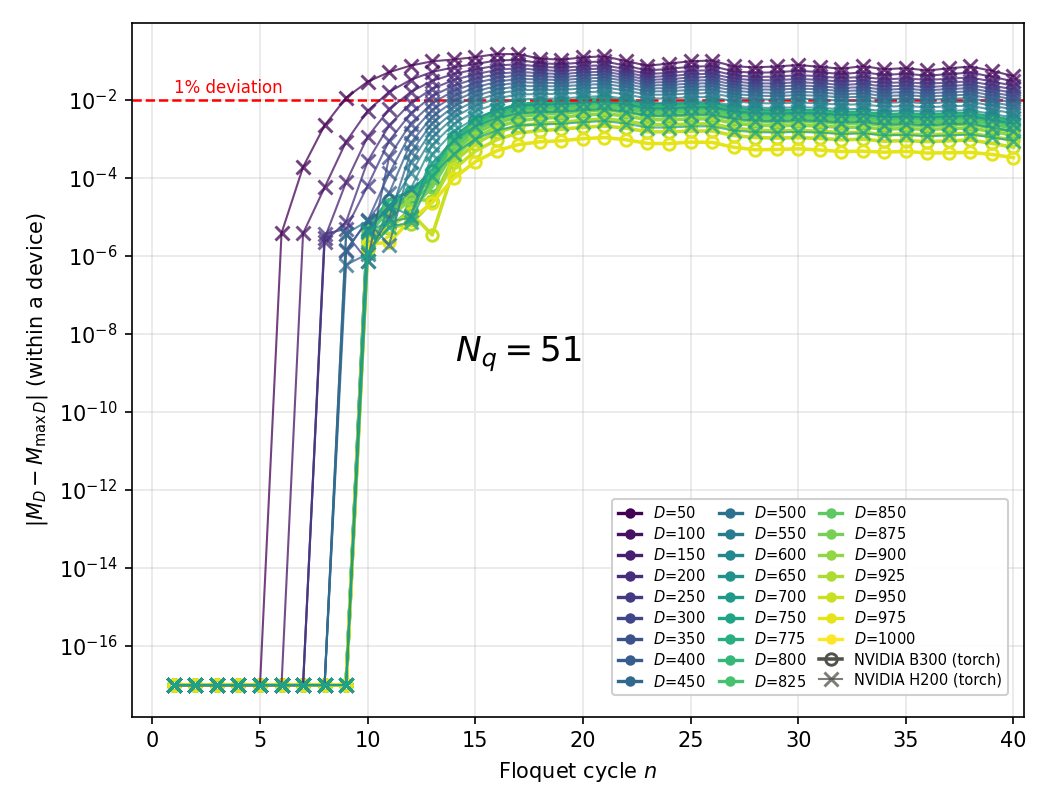}
\caption{\textbf{Convergence of the gPEPS magnetization with bond
dimension at 51 qubits.} The absolute deviation
$\lvert M_D-M_{D_{\max}}\rvert$ compares the mean magnetization at
bond dimension $D$ with that at the largest bond dimension available
on the same GPU model. Colors indicate $D$. Circles and crosses
denote results on NVIDIA B300 and H200 GPUs, respectively. The
horizontal dashed line marks a deviation of $10^{-2}$ as a guide
to the eye.}
\label{fig:dev51}
\end{figure}

\begin{figure*}[!t]
\centering
\includegraphics[width=0.95\textwidth]{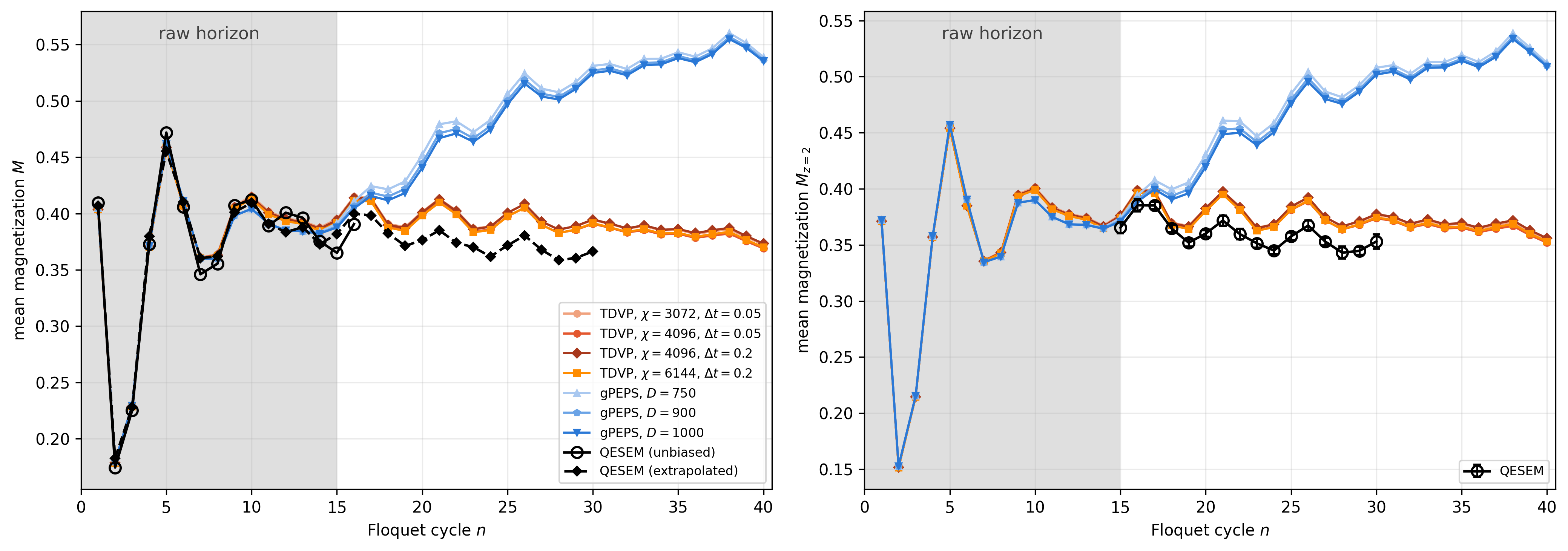}
\caption{\textbf{Comparison of raw gPEPS and TDVP magnetizations
on the 51-qubit heavy-hex lattice.} The left panel shows the mean
magnetization $M$ and the right panel shows the magnetization $\Mz$
of spins with two neighbors. Blue curves show gPEPS results for
$D=750$, $900$, and $1000$. Orange and red curves show TDVP results
for different bond dimensions $\chi$ and time steps $\Delta t$.
Black symbols denote the error-mitigated experimental measurements
of Leviatan \emph{et al.}~\cite{QedmaFloquet2026}. The shaded region
marks the first 15 Floquet cycles, over which the two methods agree
with each other and with the available measurements.}
\label{fig:raw_horizon}
\end{figure*}

\paragraph{Convergence with bond dimension.}
For the gPEPS and TDVP simulations, we first investigate the
dependence of the magnetization on the bond dimensions $D$ and
$\chi$, respectively. Agreement between successive bond dimensions
can be insufficient to establish convergence when the
truncation-induced bias varies slowly with bond dimension. We
therefore compare simulations spanning at least a factor of two
in bond dimension and examine whether the magnetization exhibits
a systematic dependence on $D$ or $\chi$ at each Floquet cycle.
For TDVP, we additionally assess the dependence on the integration
time step $\Delta t$, as described in Appendix~\ref{sec:methods_tdvp}.

Figure~\ref{fig:dev51} shows the deviation of the gPEPS magnetization
from the result obtained at the largest bond dimension on each
computational device for the 51-qubit lattice. Increasing the bond
dimension delays the onset of appreciable truncation errors and
reduces the deviation between successive simulations. However, the
onset of truncation precedes any substantial deviation in the
magnetization at large bond dimensions. We therefore assess
convergence directly through the observables of interest, since
the accumulated truncation error and the loss of state fidelity
can become appreciable while local observables remain accurately
reproduced.

\paragraph{Comparison between gPEPS and TDVP.}
The gPEPS and TDVP simulations employ different tensor-network
representations and time-evolution algorithms, providing an
independent consistency check of the finite-bond-dimension results.
On the 51-qubit lattice, both methods agree with each other and
with the error-mitigated experimental measurements through Floquet
cycle 15 for both $M$ and $\Mz$, as shown in Fig.~\ref{fig:raw_horizon}.
At later cycles, the increasing discrepancy between the two methods,
together with the systematic dependence of the magnetization on
bond dimension, indicates the onset of significant
finite-bond-dimension effects.

\paragraph{Convergence of the gPEPS W3 extrapolation.}
We assess the stability of the W3 extrapolation using the
sweep-spread diagnostic introduced in Appendix~\ref{app:w3}. At
each Floquet cycle, we examine the sensitivity of the extrapolated
magnetization to the minimum bond dimension included in the fit.
On the 51-qubit lattice, the extrapolation extends the range of
reliable magnetization estimates through cycle 21, the last cycle
at which the extrapolated magnetization agrees with the reference
data to within $10^{-2}$. At later cycles,
the increasing spread of the fitted intercepts indicates that the
available bond dimensions no longer sufficiently constrain the
extrapolation to vanishing accumulated truncation error.
The plateau windows of Table~\ref{tab:windows} end earlier because
they require the sweep spread to remain below $2\times10^{-2}$
continuously from cycle 11 (Appendix~\ref{app:drift}).

\paragraph{Validation of the gPEPS drift correction.}
We assess the accuracy of the drift-correction procedure through
the stability of the extrapolated plateau level and the dependence
of the extracted oscillatory component on bond dimension. The
plateau window is selected using the sweep-spread diagnostic,
while the residual $r(n)$ defined in Eq.~\eqref{eq:resid} is
independently evaluated at several bond dimensions. On the
51-qubit lattice, the residuals obtained at $D=500$, $700$, and
$1000$ agree to within $1$--$2\times10^{-3}$, supporting the
separation of the physical oscillation from the truncation-induced
drift.

We further account for the systematic uncertainty associated with
the slow decay of the prethermal plateau, as discussed in
Appendix~\ref{app:drift}. This contribution becomes increasingly
relevant at late Floquet cycles and determines the dominant
remaining uncertainty in the drift-corrected magnetization.

\paragraph{Convergence of the TDVP extrapolation.}
We assess the stability of the TDVP extrapolation by comparing the
magnetization obtained using different measures of the projection
residual, as described in Appendix~\ref{app:tdvp_residual}. On the
35-qubit lattice, comparison with exact dynamics allows us to
evaluate the accuracy of the four extrapolation schemes over all
40 Floquet cycles. On the larger lattices, we compare the
extrapolation based on the accumulated squared projection residual
with that based on the single-cycle residual. The agreement between
these two estimates provides a consistency check on the extrapolation
in the regime where exact dynamics are inaccessible.

\paragraph{Validation against reference data.}
The 35-qubit lattice provides an exact reference over all 40
Floquet cycles, allowing us to establish the functional forms of
the extrapolation schemes and assess the accuracy of the
drift-correction procedure (Appendix~\ref{app:exact}). We
subsequently apply these schemes to the larger lattices without
further adjustment of the extrapolation parameters.

For the 51- and 74-qubit lattices, we compare the simulated
magnetization with the error-mitigated quantum-processor
measurements of Ref.~\cite{QedmaFloquet2026} over the experimentally
accessible time intervals. The experimental measurements are used
exclusively for validation. Neither the selection of the plateau
window nor the extraction of the oscillatory component requires
experimental reference data. This enables us to extend the
simulations beyond the experimentally accessible time interval
and apply the same drift-correction procedure to the infinite
two-dimensional heavy-hex lattice.

\FloatBarrier%

\section[Validation against exact dynamics]%
{Validation against\\exact dynamics}
\label{app:exact}

The 35-qubit heavy-hex lattice provides a reference system for which
exact time evolution remains computationally feasible over all 40
Floquet cycles. We use this system to assess the accuracy of the
tensor-network simulations and establish the extrapolation procedures
described in Appendix~\ref{app:extrapolation} before applying them
to larger lattices.

\paragraph{Exact statevector evolution.}
We simulate the Floquet dynamics of the 35-qubit lattice shown in
Fig.~\ref{fig:geometries}(a) by directly applying the Floquet operator
defined in Eq.~\eqref{eq:UF} to the full quantum state. The lattice
is extracted from the reconstructed coupling graph of the 156-qubit
IBM Heron processor, whose connectivity we verify against the
device layout.

Starting from the fully polarized product state
$\ket{\psi_0}=\ket{0}^{\otimes 35}$, we successively apply the three
layers of the Floquet operator using the drive parameters specified
in Eq.~\eqref{eq:params}. Within each layer, the single-spin rotations
about the $z$ axis and the two-spin Ising interactions are diagonal
in the computational basis and are combined into a single phase
factor for each basis state. The transverse-field rotations are
applied as single-qubit gates. We perform the evolution in
double-precision complex arithmetic (\texttt{complex128}), with a
deviation of the state norm from unity below $10^{-12}$ over all
40 Floquet cycles.

After each complete Floquet cycle, we evaluate the local
magnetizations $\langle Z_i\rangle$, from which we obtain the mean
magnetization $M$ and the magnetization $\Mz$ of two-coordinated
sites according to Eqs.~\eqref{eq:M} and~\eqref{eq:Mz2}, respectively.

\paragraph{Validation of gPEPS.}
Figure~\ref{fig:dc35} compares the exact magnetization dynamics with
the gPEPS and TDVP simulations. At $D=1100$, the raw gPEPS
magnetization develops a systematic upward drift beyond cycle 15,
reaching $M\approx0.54$ at cycle 40. The drift-correction procedure
described in Appendix~\ref{app:drift} substantially reduces this
deviation while preserving the oscillatory component of the
magnetization.

Table~\ref{tab:rms} summarizes the root-mean-square deviations from
the exact dynamics over successive time intervals. For the mean
magnetization $M$, the drift correction reduces the deviation over
cycles 36--40 from $1.85\times10^{-1}$ to $1.73\times10^{-2}$.
A comparable improvement is obtained for $\Mz$, for which the
deviation decreases from $1.76\times10^{-1}$ to $1.88\times10^{-2}$.
The remaining systematic deviation is consistent with the slow decay
of the prethermal plateau discussed in Appendix~\ref{app:drift}.

\paragraph{Validation of TDVP.}
For the TDVP simulations, we deliberately restrict the MPS bond
dimension to $\chi\leq512$ to reproduce the regime of limited
entanglement capacity encountered in the larger systems. Although
the raw TDVP magnetization exhibits a smaller upward drift
than the corresponding gPEPS result, a systematic deviation from
the exact dynamics remains visible at late Floquet cycles.

The projection-residual extrapolation described in
Appendix~\ref{app:tdvp_residual} substantially reduces this deviation
for both $M$ and $\Mz$. As shown in Figs.~\ref{fig:dc35}
and~\ref{fig:TDVP_L35_fit}, the residual-extrapolated magnetization
closely follows the exact dynamics throughout the 40-cycle interval.
The agreement obtained using the accumulated and single-cycle
projection residuals further supports the consistency of the
extrapolation procedure.

The comparison with exact dynamics establishes the accuracy and
limitations of both tensor-network approaches in the regime of
increasing entanglement. We subsequently apply the extrapolation
and drift-correction procedures to the 51- and 74-qubit lattices
without further adjustment of their parameters.

\section[Site-resolved magnetization dynamics]%
{Site-resolved magnetization\\dynamics}
\label{app:siteclass}

To investigate the spatial origin of the late-cycle oscillation, we
analyze the longitudinal magnetization of different classes of sites
on the heavy-hex lattice. Following the classification introduced in
Appendix~\ref{app:finite_geometries}, we distinguish between
two-coordinated boundary sites, two-coordinated interior sites, and
three-coordinated junctions. This decomposition allows us to separate
the contributions of lattice coordination and proximity to the
boundary to the oscillatory response.

\paragraph{Extraction of the oscillation amplitude.}
For each class of sites, we calculate the average longitudinal
magnetization and fit its time dependence over Floquet cycles 15--30
using the functional form introduced by Leviatan
\emph{et al.}~\cite{QedmaFloquet2026},
\begin{equation}
M_\alpha(n) = C_\alpha e^{-\gamma_\alpha n}
+ A_\alpha \cos\left(\frac{2\pi n}{T_\alpha}+\phi_\alpha\right),
\label{eq:siteclass_fit}
\end{equation}
where $\alpha$ denotes the site class, $C_\alpha$ and $\gamma_\alpha$
characterize the slowly decaying prethermal plateau, and $A_\alpha$,
$T_\alpha$, and $\phi_\alpha$ denote the amplitude, period, and phase
of the oscillatory component, respectively.

For the 35-qubit lattice, we obtain the site-resolved magnetization
directly from the exact statevector evolution described in
Appendix~\ref{app:exact}. For the gPEPS simulations, we apply the
drift-correction procedure of Appendix~\ref{app:drift} independently
to each site before averaging over the corresponding site class.
Table~\ref{tab:siteclass} reports the amplitudes from the
time-domain fits. The lower panel of Fig.~\ref{fig:siteclass_fb}
plots the results for two-coordinated spins against the boundary
fraction $f_{\mathrm b}$.

As a consistency check, we compare the site-resolved amplitudes
obtained from the drift-corrected gPEPS simulations with those
obtained from exact dynamics on the 35-qubit lattice. The two
calculations agree to within $4\times10^{-4}$ for all three site
classes, supporting the application of the drift-correction procedure
to local observables.

\begin{table}[!htb]
\centering
\scriptsize
\setlength{\tabcolsep}{1.5pt}
\begin{tabular*}{\columnwidth}{@{\extracolsep{\fill}}lccccc@{}}
\toprule
$\Nq$ & $f_{\mathrm b}$ & Boundary & Interior & Junction & All \\
 & & $z=2$ & $z=2$ & $z=3$ & $z=2$ \\
\midrule
35 (exact) & 0.83 & 15.3(1.7) & 2.9(1.8) & 3.6(1.7) & 12.9(1.4) \\
35 (gPEPS) & 0.83 & 15.3(2.2) & 2.6(1.7) & 4.0(1.8) & 12.9(2.1) \\
51 & 0.76 & 20.0(2.6) & 3.2(2.2) & 3.3(2.1) & 15.6(2.5) \\
74 & 0.71 & 12.6(2.6) & 3.5(2.2) & 3.1(1.9) & 10.0(2.1) \\
$\infty$ (2D) & 0 & --- & 2.7(2.3) & --- & 2.7(2.3) \\
\bottomrule
\end{tabular*}
\caption{\textbf{Magnetization oscillation amplitudes by site
class.} We fit the longitudinal magnetization over Floquet cycles
15--30 using Eq.~\eqref{eq:siteclass_fit}. Amplitudes are in units
of $10^{-3}$, with one standard error in parentheses. The last column
includes all spins with two neighbors, of which a fraction
$f_{\mathrm b}$ lie on the boundary [Eq.~\eqref{eq:boundary_fraction}].
The last row represents the infinite two-dimensional lattice with
the five- and ten-site unit cells of Appendix~\ref{app:infinite_lattice}.}
\label{tab:siteclass}
\end{table}

\paragraph{Boundary contribution to the magnetization.}
The magnetization of two-coordinated sites can be decomposed into
the contributions from boundary and interior sites according to
\begin{equation}
\Mz(n) = f_{\mathrm b}M_{\mathrm b}(n)
+ (1-f_{\mathrm b})M_{\mathrm i}(n),
\label{eq:siteclass_magnetization}
\end{equation}
where $M_{\mathrm b}(n)$ and $M_{\mathrm i}(n)$ denote the
corresponding class-averaged magnetizations, and $f_{\mathrm b}$
is the fraction of two-coordinated sites located on the boundary.

For the finite patches in Table~\ref{tab:siteclass}, the
amplitudes fitted separately to the three signals satisfy
\begin{equation}
A_{z=2} \simeq f_{\mathrm b}A_{\mathrm b}
+ (1-f_{\mathrm b})A_{\mathrm i},
\label{eq:siteclass_amplitude}
\end{equation}
with deviations of approximately $3\times10^{-4}$ or less.
This agreement is empirical. The amplitude of a sum of
oscillations depends on their relative phases, which the fits
allow to vary independently.

The drift-corrected gPEPS amplitudes of $\Mz$ are
$(12.9\pm2.1)\times10^{-3}$, $(15.6\pm2.5)\times10^{-3}$, and
$(10.0\pm2.1)\times10^{-3}$ for the 35-, 51-, and 74-qubit lattices,
respectively. These values agree within the corresponding
uncertainties with the amplitudes $(13\pm1)\times10^{-3}$,
$(13\pm1)\times10^{-3}$, and $(8\pm1)\times10^{-3}$ reported in
Table~IV of Ref.~\cite{QedmaFloquet2026}.

\paragraph{Fourier spectra by site class.}
The upper panels of Fig.~\ref{fig:siteclass} show the Fourier
amplitudes of the detrended magnetization. The boundary spins exhibit
a pronounced peak near $f_0=1/4.8\simeq0.21$ per Floquet cycle.
At 35 qubits, gPEPS reproduces the peak seen in the exact dynamics.
At 51 and 74 qubits, both gPEPS and TDVP resolve it. Interior spins
with the same coordination and three-coordinated junctions show
much smaller amplitudes at $f_0$.

To relate this peak to $\Mz$, consider the complex Fourier
coefficient $\widetilde M_\alpha(f)$ of each trace over a common
cycle window $\mathcal I$. Up to a common normalization, it is
$\sum_{n\in\mathcal I}(\mathcal D M_\alpha)(n)e^{-2\pi i f n}$,
where $\mathcal D$ denotes detrending. For a common linear detrending
operation, Eq.~\eqref{eq:siteclass_magnetization} gives exactly
{\begin{equation}
\widetilde M_{z=2}(f)=
f_{\mathrm b}\widetilde M_{\mathrm b}(f)
+(1-f_{\mathrm b})\widetilde M_{\mathrm i}(f).
\label{eq:siteclass_fourier}
\end{equation}
}
The interior contribution can therefore change the magnitude
of the boundary term by at most
\mbox{$(1-f_{\mathrm b})|\widetilde M_{\mathrm i}(f)|$}, irrespective of
phase. Even at 74 qubits, 41 of the 58 two-coordinated spins lie on
the boundary (Table~\ref{tab:geometries}). The small interior signal
at $f_0$ and its low weight together explain why the boundary peak
dominates the spectrum of $\Mz$.

\paragraph{Resolution of the oscillation amplitude.}
The fitting function in Eq.~\eqref{eq:siteclass_fit} can yield a
finite oscillation amplitude even in the absence of a periodic
signal. In particular, allowing the period and phase to vary
introduces the possibility of fitting fluctuations in the
magnetization to an oscillatory component. To estimate the
resolution of the fitting procedure, we perform two complementary
numerical tests.

First, we apply the fitting procedure to a smoothly decaying plateau
supplemented with Gaussian noise of standard deviation
$3\times10^{-3}$, obtaining an amplitude of $2.2\times10^{-3}$.
Second, we randomly permute the temporal ordering of the residual
magnetization obtained from the infinite two-dimensional lattice.
This procedure preserves the distribution of the residuals while
removing their temporal correlations. Fitting the resulting signal
yields an amplitude of $4\times10^{-3}$.

These tests give an empirical resolution of approximately
$(3$--$4)\times10^{-3}$ for the amplitudes fitted in the time
domain. This estimate applies to the fit in
Eq.~\eqref{eq:siteclass_fit} alone.
The amplitudes obtained for the interior sites and three-coordinated
junctions are comparable to this scale, whereas the boundary
amplitudes substantially exceed it.

We further repeat the fit for the exact 35-qubit dynamics with the
oscillation period fixed to $T=4.8$ Floquet cycles. The fitted
amplitude of the interior sites decreases from
$(2.9\pm1.8)\times10^{-3}$ to $(1.8\pm1.9)\times10^{-3}$, while
the boundary amplitude remains approximately $15.3\times10^{-3}$.
This provides additional evidence that the oscillation at the
experimentally observed period originates predominantly from the
boundary sites.

\paragraph{Oscillatory response in the thermodynamic limit.}
The two thermodynamic limits considered in this work differ in the
fraction of boundary sites that contribute to $\Mz$. For the
infinitely long heavy-hex ladder, the 23-site unit cell retains ten
boundary sites among its seventeen two-coordinated sites,
corresponding to $f_{\mathrm b}=10/17$.
Weighting the finite-patch boundary amplitudes in
Table~\ref{tab:siteclass} by this fraction gives an estimated
contribution of $(0.7$--$1.2)\times10^{-2}$ to the ladder oscillation
in $\Mz$. This estimate uses only the finite patches. The direct
iTDVP calculation independently resolves the oscillation on the
infinite ladder (Fig.~\ref{fig:ladderINF}, top).

For the infinite two-dimensional heavy-hex lattice, translational
invariance eliminates the boundary contribution. Applying the same
fitting procedure to the drift-corrected gPEPS magnetization yields
an amplitude of $(2.7\pm2.3)\times10^{-3}$, which lies within the
estimated resolution of the fit. We therefore resolve no oscillation
at the characteristic period of the finite lattices.

Both the five- and ten-site unit cells exhibit additional fluctuations
at late Floquet cycles, as shown in Fig.~\ref{fig:dcINF}. These
fluctuations occur on a shorter timescale, with a dominant Fourier
component corresponding to a period of approximately 3.2 Floquet
cycles over the interval $22\leq n\leq40$. They are already present
in the raw gPEPS results and exhibit a weak dependence on bond
dimension. Increasing the bond dimension from $D=500$ to $D=1275$
reduces their standard deviation over this interval from 0.012 to
0.009.

The onset of these fluctuations coincides with the accumulated
truncation error exceeding unity. Their characteristic timescale is
shorter than the 4.8-cycle period of the oscillation observed on the
finite lattices and the infinite ladder.

Taken together, the site-resolved analysis and the infinite-system
simulations support a predominantly boundary origin of the observed
oscillation. The two-dimensional simulations are consistent
with a prethermal plateau, but we resolve no oscillation at the
4.8-cycle period of the finite patches.

\section[Computational benchmarks and resource requirements]%
{Computational benchmarks\\and resource requirements}
\label{app:cost}

A single gPEPS run gives the raw magnetization. To quantify
the cost of drift correction, we sum the GPU time across all bond
dimensions. We compare this total with the quantum processing unit
(QPU) time reported for each error-mitigation protocol by Leviatan
\emph{et al.}~\cite{QedmaFloquet2026}.

\begin{figure*}[!t]
\centering
\includegraphics[width=0.95\textwidth]{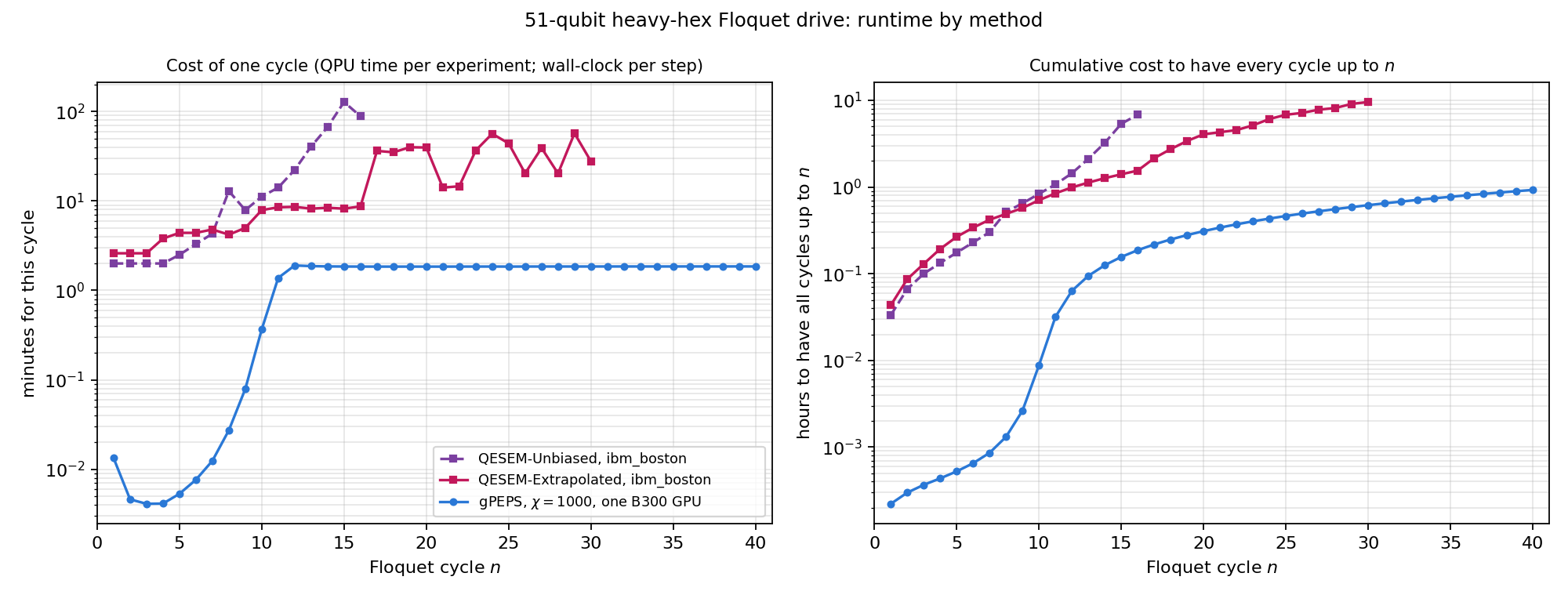}
\par\smallskip
{\small\begin{tabular*}{0.88\textwidth}{@{\extracolsep{\fill}}lrr@{}}
\toprule
51-qubit calculation & Through cycle 30 & Through cycle 40 \\
\midrule
gPEPS, single $D=1000$ run & 37.1 min & 55.6 min \\
gPEPS, all 26 runs for drift correction & 6.0 GPU-hours & 9.0 GPU-hours \\
QESEM-Extrapolated & 9.57 QPU-hours & --- \\
\bottomrule
\end{tabular*}\par}
\caption{\small \textbf{Quantum and classical runtimes for the
51-qubit heavy-hex lattice.} The left panel compares the QPU time
per Floquet cycle for QESEM-Unbiased (purple) and QESEM-Extrapolated
(magenta) with the wall-clock time per cycle for a single gPEPS run
at $D=1000$ on an NVIDIA B300 GPU (blue). The right panel shows the
cumulative time through cycle $n$. The QPU times are from Tables~II
and~III of Ref.~\cite{QedmaFloquet2026}. The table below the panels
gives cumulative times through cycles 30 and 40. The total for all
26 gPEPS runs used for drift correction includes
the single run shown in blue. The experimental series ends at
cycle 30.}
\label{fig:cost_qpu}
\end{figure*}

\paragraph{Quantum computational resources.}
For the 51-qubit experiment on the IBM Heron processor
\texttt{ibm\_boston}, the QPU times in Fig.~\ref{fig:cost_qpu}
include all circuit variants and measurements for each protocol.
Cycles in the same batch share the cost of device characterization.

For QESEM-Unbiased, the sampling cost of probabilistic error
cancellation increases rapidly with circuit volume. The QPU time
rises from about 2 minutes per cycle for the first four cycles to
128 minutes at cycle 15.

QESEM-Extrapolated employs zero-noise extrapolation, using
measurements at different noise levels to estimate the magnetization
in the absence of noise. This procedure reduces the sampling
overhead and allows the experiment to reach 30 Floquet cycles.
The two estimators are evaluated at different target precisions,
approximately $1.5\times10^{-2}$ and $5\times10^{-3}$ for
QESEM-Unbiased and QESEM-Extrapolated, respectively.

The total QPU times reported in Table~VII of
Ref.~\cite{QedmaFloquet2026} are 6.84 hours through cycle 16 for
QESEM-Unbiased and 9.57 hours through cycle 30 for
QESEM-Extrapolated, corresponding to a combined quantum-processor
time of approximately 16.4 hours. Both protocols cover the
first 16 cycles. For the comparison through cycle 30 we use the
9.57 QPU-hours for QESEM-Extrapolated alone.

\begin{figure*}[!t]
\centering
\includegraphics[width=0.95\textwidth]{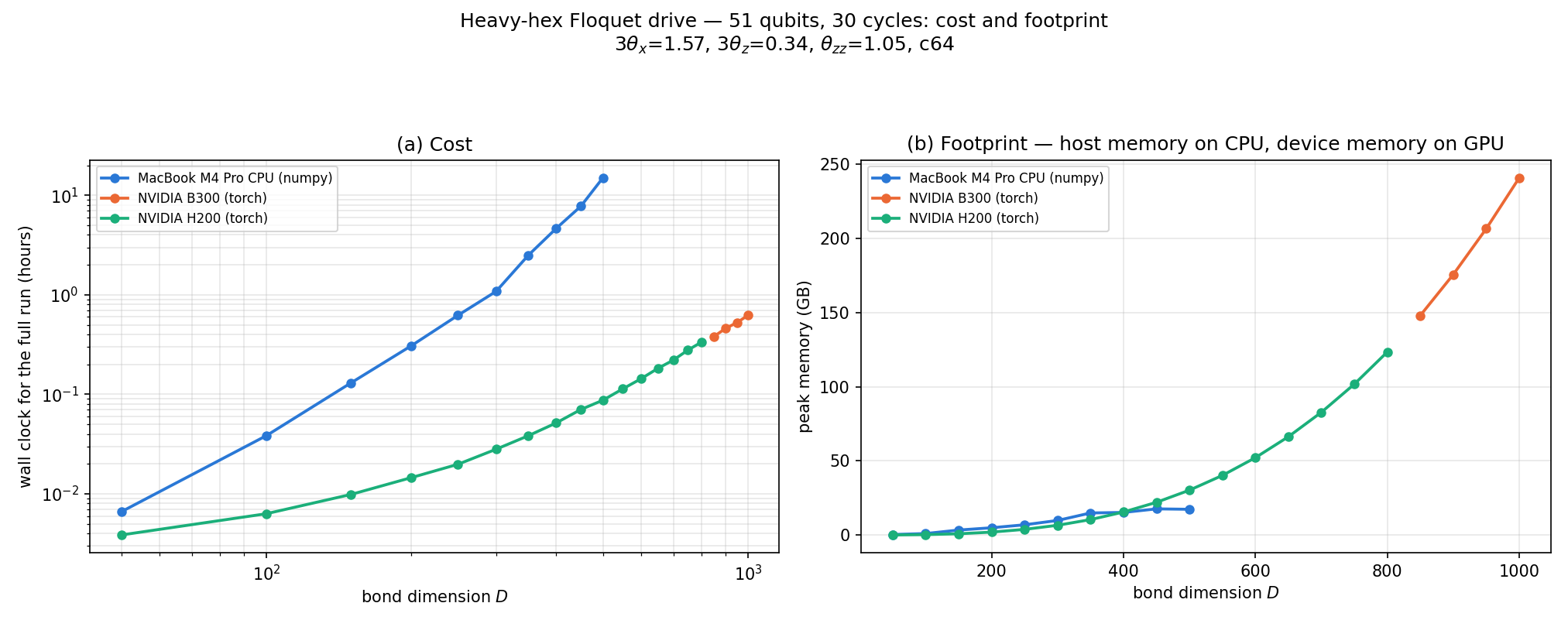}
\caption{\small \textbf{Runtime and memory requirements of gPEPS
at 51 qubits.} Panels (a) and (b) show the wall-clock time and peak
memory consumption, respectively, as functions of the bond dimension
$D$ for 30 Floquet cycles. We run \swname{Entropy} on an Apple M4 Pro
CPU with the NumPy backend (blue) and on NVIDIA H200 (green) and B300
(orange) GPUs with the PyTorch backend. Peak memory refers to host
memory for the CPU runs and device memory for the GPU runs.}
\label{fig:cost51}
\end{figure*}

\begin{figure*}[!t]
\centering
\includegraphics[width=0.95\textwidth]{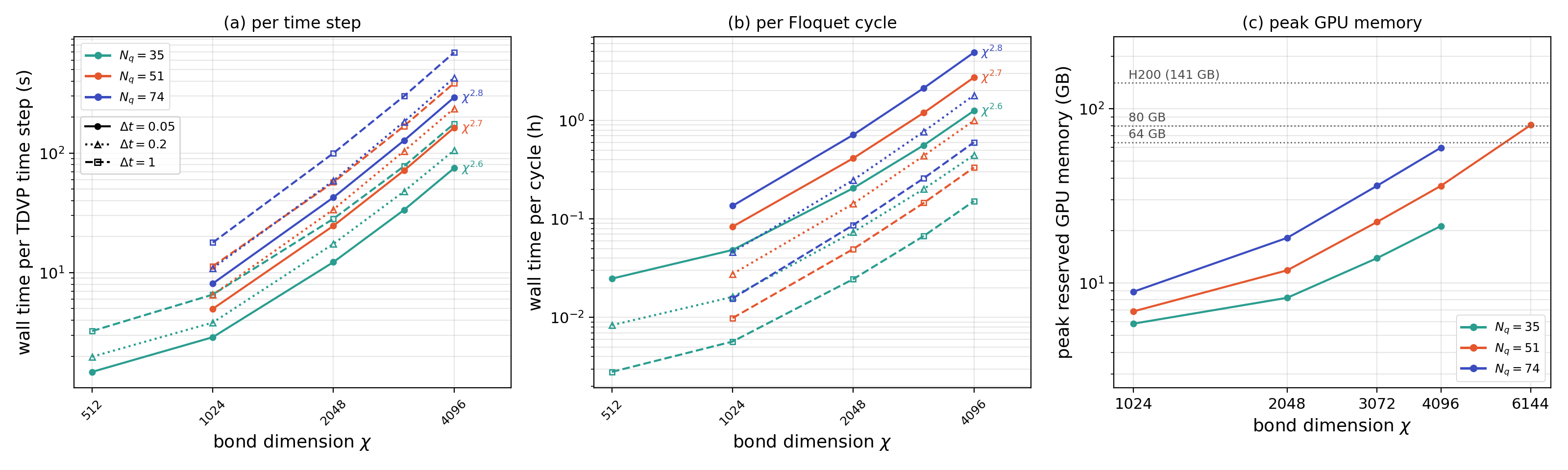}
\caption{\small \textbf{Runtime and memory requirements of TDVP
on the 35-, 51-, and 74-qubit heavy-hex lattices.} Panels (a)--(c)
show the wall-clock time per integration step, the wall-clock time
per Floquet cycle, and the peak reserved GPU memory, respectively,
as functions of the MPS bond dimension $\chi$. Teal, orange, and
blue curves correspond to 35, 51, and 74 qubits, respectively.
In (a) and (b), solid, dotted, and dashed lines denote time steps
$\Delta t=0.05$, $0.2$, and $1$, respectively. Each Floquet cycle
requires $3/\Delta t$ integration steps. The power laws show the
measured runtime scaling at $\Delta t=0.05$. All simulations run on
a single NVIDIA H200 GPU.}
\label{fig:costTDVP}
\end{figure*}

\paragraph{Computational cost of gPEPS.}
We benchmark the \swname{Entropy} implementation using
single-precision complex arithmetic (\texttt{complex64}) on the
devices shown in Fig.~\ref{fig:cost51}. As entanglement grows, the
bond dimension increases until it reaches its cap. The runtime per
cycle then remains nearly constant even as truncation errors accumulate.

For the 51-qubit lattice at $D=1000$, the maximum bond dimension
is reached around cycle 12. Each subsequent Floquet cycle requires
approximately 1.9 minutes on a single NVIDIA B300
GPU, as shown in Fig.~\ref{fig:cost_qpu}. The simulation reaches
cycles 30 and 40 in 37.1 and
55.6 minutes, respectively, with a peak GPU
memory consumption of 241~GB. For the 74-qubit lattice, the
simulation at $D=875$ reaches cycle 40 in
56.5 minutes with a peak memory consumption of
226~GB on the same GPU architecture.

The extrapolation and drift-correction procedures described in
Appendices~\ref{app:w3} and~\ref{app:drift} require simulations at
multiple bond dimensions. For the 51-qubit lattice, the complete
series of 26 simulations spanning $D=50$ to $1000$ requires a total
of 6.0 GPU-hours through cycle 30 and
9.0 GPU-hours through cycle 40, using NVIDIA H200
and B300 GPUs.

\paragraph{Computational cost of TDVP.}
We benchmark TDVP on a single NVIDIA H200 GPU
(Fig.~\ref{fig:costTDVP}). Each Floquet cycle requires $3/\Delta t$
integration steps across three layers
(Appendix~\ref{sec:methods_tdvp}). Constructing Krylov subspaces
at each step becomes particularly costly at large $\chi$ and
small $\Delta t$.

Over the range of bond dimensions considered, the measured runtime
at $\Delta t=0.05$ exhibits an approximately subcubic dependence on
$\chi$, with effective scaling exponents of 2.6, 2.7, and 2.8 for
the 35-, 51-, and 74-qubit lattices, respectively. For the 51-qubit
lattice at $\chi=4096$ and $\Delta t=0.2$, a single Floquet cycle
requires approximately one hour, with a peak GPU memory consumption
below 64~GB.

At these parameters, TDVP uses less memory than the
largest gPEPS run but requires substantially more time per cycle.

\paragraph{Comparison of computational resources.}
Table~\ref{tab:cost} summarizes the computational resources required
by the different simulation methods. At a common evolution time of
30 Floquet cycles on the 51-qubit lattice, the complete set of gPEPS
simulations used for drift correction requires
6.0 GPU-hours, while the QESEM-Extrapolated
measurements require 9.57 QPU-hours. Extending the drift-corrected
gPEPS simulations to 40 Floquet cycles requires an additional
3.0 GPU-hours.

GPU-hours and QPU-hours measure time on different devices,
so their ratio does not establish a speedup. The relevant comparison
is the depth at which each method resolves the magnetization
oscillation. At 51 qubits, the root-mean-square deviation of the
drift-corrected gPEPS estimate of $\Mz$ from experiment is about
$5\times10^{-3}$, comparable to the mean experimental uncertainty
of $4\times10^{-3}$ (Section~\ref{sec:results_7174}).

The full gPEPS calculation thus reproduces the measured
oscillation with modest classical resources and follows it ten cycles
beyond the last 51-qubit measurement.

\end{document}